\documentclass[a4paper,twocolumn,10pt]{article}
\PassOptionsToPackage{hyperfootnotes=false}{hyperref}
\usepackage[noflushend]{free-format}
\usepackage[english]{babel}
\addto\captionsenglish{}

\usepackage{microtype}
\usepackage[raggedright]{titlesec}
\titlespacing*{\section}{0pt}{11pt plus 2pt minus 2pt}{6pt plus 1pt}
\titlespacing*{\subsection}{0pt}{9pt plus 2pt minus 1pt}{4pt plus 1pt}
\titlespacing*{\subsubsection}{0pt}{8pt plus 1pt minus 1pt}{3pt plus 1pt}
\AtBeginDocument{%
\setlength{\abovedisplayskip}{6pt plus 2pt minus 2pt}%
\setlength{\belowdisplayskip}{6pt plus 2pt minus 2pt}%
\setlength{\belowdisplayshortskip}{4pt plus 2pt minus 2pt}%
}

\newcommand{\sat}{\operatorname{sat}}

\newcommand{\Z}{\mathbb{Z}}
\newcommand{\EFHEC}{\mbox{\textsf{Client-Computed-NL}}}
\newcommand{\CFHEC}{\mbox{\textsf{Server-Computed-NL}}}

\runningtitle{Real-Time Encrypted Nonlinear Control}

\title{Real-Time Encrypted Nonlinear Control:\\
Swing-Up and Stabilization of a Rotary Inverted Pendulum}

\authorlist{%
\corrauthor{Uta Kawakami}{1}{0009-0002-8631-8388}\quad
\aut{Kaoru Teranishi}{2}{0000-0001-6725-7773}\quad
\aut{Taichi Ikezaki}{3}{0009-0003-4902-9218}\quad
\aut{Kenji Sawada}{1}{0000-0001-8935-0434}
}
\affiliationlist{%
\aff{1}{Graduate School of Engineering, The University of Osaka, Osaka 565-0871, Japan}\\
\aff{2}{Graduate School of Information Science and Technology, The University of Osaka, Osaka 565-0871, Japan}\\
\aff{3}{Faculty of Environmental, Life, Natural Science and Technology, Okayama University, Okayama 700-8530, Japan}
}
\correspondingemail{uta.kawakami@misc.mech.eng.osaka-u.ac.jp}
\otheremails{%
k-teranishi@ist.osaka-u.ac.jp;\; t.ikezaki@okayama-u.ac.jp;\; knj.sawada@mech.eng.osaka-u.ac.jp }

\begin{document}

\maketitle

\frontnotes{%
\statement{Funding Statement}{%
This work was supported by JST BOOST under Grant No. JPMJBS2402, and by JST CREST under Grant Nos. JPMJCR23M4 and JPMJCR23M2.}
\statement{Conflict of Interest Statement}{%
The authors declare no conflicts of interest.}
\statement{Data Availability Statement}{%
The data that support the findings of this study are available from the corresponding author upon reasonable request.}
\statement{Ethics Approval Statement, Patient Consent Statement, Permission to Reproduce Material from Other Sources, and Clinical Trial Registration}{%
Not applicable.}
}

\begin{abstract} 
    Homomorphic encryption enables a remote server to compute control inputs without accessing plaintext control data, but the restricted arithmetic and computational cost of encrypted operations make real-time nonlinear control difficult.
    This study develops two implementations of a nonlinear dynamic controller for confidential outsourced computation.
    A rotary inverted pendulum is used because automatic swing-up requires nonlinear control before local stabilization can take over.
    Both implementations use Cheon--Kim--Kim--Song (CKKS) encryption.
    In one, the plant-side computer evaluates the original nonlinear functions and outsources only the encrypted weighted sum.
    In the other, the server uses polynomial approximations to compute the control input and recursively update the controller state on encrypted data.
    The client applies the saturation limits.
    In hardware experiments with the client and server on a shared workstation, both implementations achieved automatic swing-up from downward rest followed by upright stabilization at 60 Hz using CKKS parameters providing 128-bit security.
    Server-side nonlinear evaluation increased processing time.
    In this implementation, polynomial approximation contributed substantially more to input error than CKKS arithmetic did.
    These results demonstrate the feasibility of real-time encrypted nonlinear control and clarify the computational and numerical costs of extending confidential computation to nonlinear controller evaluation.
\end{abstract}

\keywords{encrypted control, secure control, homomorphic encryption, networked control systems, cyber-physical systems security, rotary inverted pendulum}

\section{Introduction}\label{sec:introduction}

    Networked control systems connect physical processes to computing resources for monitoring, coordination, and control.
    Such connectivity enables flexible resource sharing and remote deployment of monitoring and control functions.
    However, it also introduces vulnerabilities, as communication can be intercepted or falsified, and external computing platforms can learn the operational data they process \cite{SchulzeDarup2021}.
    Consequently, disclosed measurements and controller parameters can reveal plant behavior and facilitate attacks on the physical process \cite{Teixeira2015}.
    Protecting these data therefore requires strict attention to both their transmission and their subsequent use by external computing services.

\begin{figure}[t]
        \centering
        \begin{subfigure}[b]{\linewidth}
            \centering
            \includegraphics[width=0.9\linewidth]{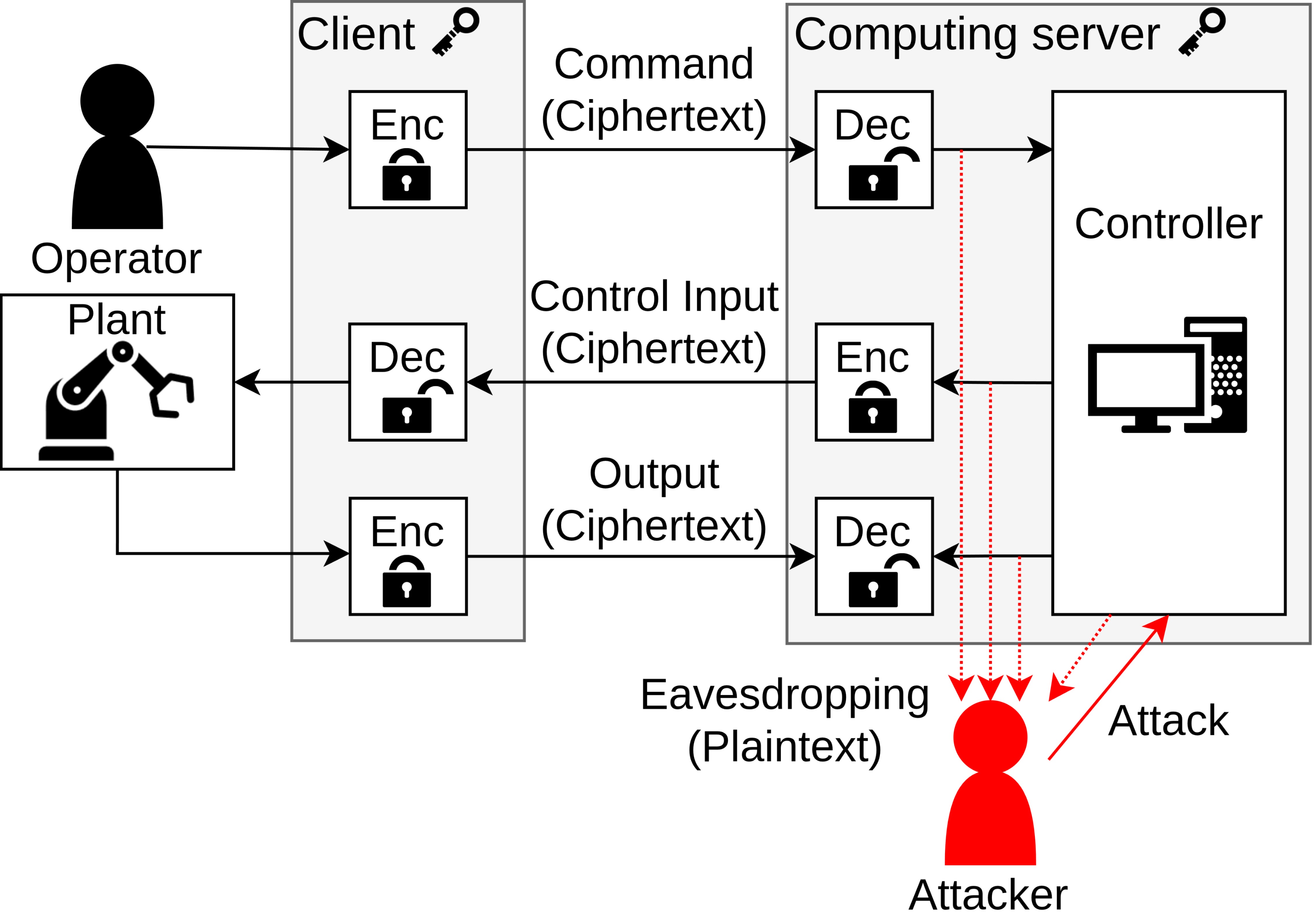}
            \vspace{-1mm}
            \caption{Transport Layer Security (TLS) with plaintext computation at the server.}
            \label{fig:tls_computation}
        \end{subfigure}
        \begin{subfigure}[b]{\linewidth}
            \centering
            \includegraphics[width=0.9\linewidth]{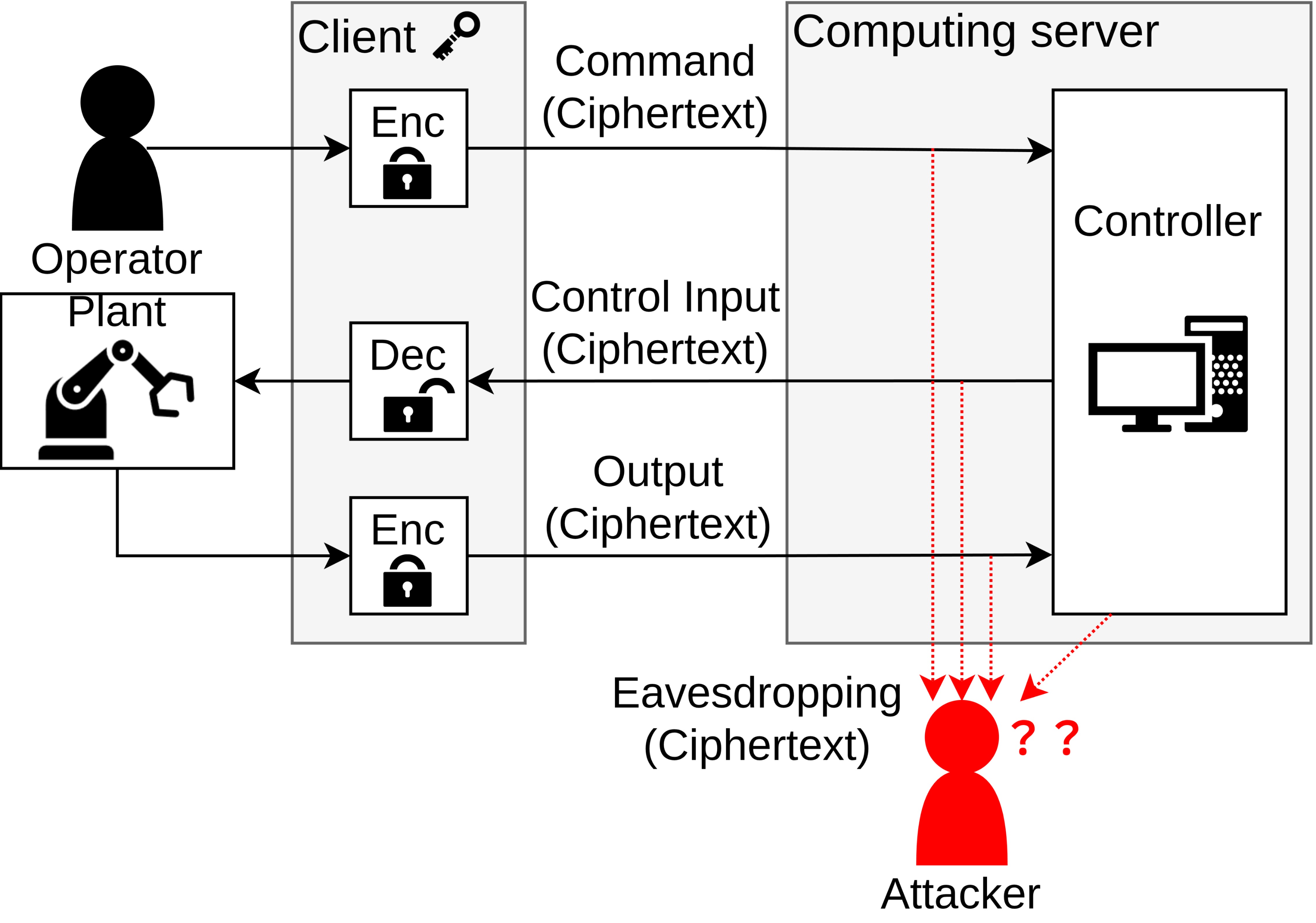}
            \vspace{-1mm}
            \caption{Encrypted control with ciphertext computation at the server.}
            \label{fig:he_computation}
        \end{subfigure}
        \caption{Confidentiality during outsourced controller computation. TLS protects data in transit. Homomorphic encryption also protects the numerical data used by the server.}
        \label{fig:confidentiality}
    \end{figure}

    Conventional network encryption protects data during transmission.
    For example, Transport Layer Security (TLS) protects messages from interception and falsification during communication \cite{Rescorla2018}.
    However, the receiving server must eventually decrypt these messages to perform ordinary computations, as illustrated in Fig.~\ref{fig:confidentiality}(\subref{fig:tls_computation}).
    Thus, outsourcing computation conventionally requires trusting the server with plaintext data.

    Encrypted control removes this critical vulnerability by utilizing homomorphic encryption (HE) to perform mathematical operations directly on ciphertexts \cite{Kogiso2015}.
    As shown in Fig.~\ref{fig:confidentiality}(\subref{fig:he_computation}), the server returns an encrypted result without ever decrypting its inputs.
    However, this protection inherently restricts the available arithmetic operations.
    The Cheon--Kim--Kim--Song (CKKS) scheme, for instance, supports approximate additions and multiplications but cannot directly evaluate trigonometric functions or logical comparisons \cite{Cheon2017}.
    Furthermore, successive encrypted multiplications rapidly consume the available precision and ciphertext levels, while scaling up the encryption parameters significantly increases the computational burden.
    Implementing an encrypted controller therefore requires an HE-compatible arithmetic representation that preserves numerical accuracy and meets the sampling deadline.

    To date, encrypted control has been studied extensively, primarily for linear controllers.
    Because linear state-feedback laws consist almost entirely of additions and scalar multiplications, they can be efficiently evaluated using additively homomorphic encryption \cite{Farokhi2017}.
    Hardware experiments have demonstrated real-time operation for linear feedback \cite{Tran2020,Farokhi2017}, PID control \cite{Kogiso2018PID}, and constrained electrical-drive control \cite{Baldi2026MPC}.
    For linear dynamic feedback, realizations with integer state matrices or finite input--output histories permit repeated encrypted evaluation \cite{Kim2023,Teranishi2024}.
    Client-aided secure two-party computation also supports dynamic control without decrypting the controller state \cite{TeranishiTanaka2025}.
    Dynamic quantization and arithmetic-error analysis address the numerical effects of repeated updates \cite{Kishida2019,Jang2025}.
    Together, these studies show how controller memory and numerical accuracy can be maintained across samples.

    Extending these methods to nonlinear plants and controllers requires handling nonlinear operations under encryption.
    One approach is to apply a linear controller near an equilibrium, as demonstrated by encrypted inverted-pendulum stabilization \cite{Tran2020}.
    The operating region of this approach is limited by the accuracy of the local linear approximation.
    To expand the operating region, several studies have explored nonlinear control laws while deliberately keeping the outsourced encrypted computations linear.
    For an antagonistic pneumatic artificial-muscle actuator, a nonlinear controller was approximated by polynomials and transformed into a weighted sum of nonlinear features.
    In that approach, the client forms nonlinear features, the server computes encrypted coefficient--feature products, and the client decrypts and sums the products \cite{Takeda2025}.
    Similarly, for piecewise-affine control, the client determines the active region containing the current state, leaving the server to evaluate only the corresponding affine law \cite{SchulzeDarup2018MPC}.
    Encrypted feedback linearization also evaluates nonlinear model-dependent terms at the client before delegating their linear combination to the server \cite{Teranishi2020AIM}.
    An experimentally validated polynomial controller likewise forms monomials at the client and combines them with encrypted coefficients at the server under the Brakerski/Fan--Vercauteren (BFV) scheme \cite{Holaza2026}.
    This division limits the depth of encrypted arithmetic by retaining nonlinear feature evaluation at the client.

    Other approaches extend encrypted evaluation to nonlinear operations.
    Polynomial feedback has been realized with additive HE and secret sharing \cite{SchulzeDarup2020}, and nonlinear formation control with mixed quantization \cite{Marcantoni2023}.
    FHECAP extends linear feedback with encrypted nonlinear actuation \cite{Bian2025}.
    ENClose evaluates nonlinear maps using encrypted segment selection and functional bootstrapping, which also manages ciphertext noise \cite{Bian2026}.
    More recently, a lifted-state representation with bootstrapping has enabled recursive nonlinear dynamic control within the reported benchmark sampling periods \cite{Jung2026Nonlinear}.

    Meeting a sampling deadline does not establish closed-loop performance.
    During large nonlinear motions, approximation and delay can change how the plant enters the local stabilizer's operating region.
    Errors in a retained controller state can also propagate across samples.
    Choosing which calculations to delegate therefore requires separating the effects of changes in the control law from those of arithmetic error and processing time over the complete task.

    We investigate which parts of a nonlinear dynamic controller can be evaluated on encrypted data while preserving real-time control throughout a large maneuver and subsequent stabilization.
    As a representative benchmark, we consider a rotary inverted pendulum, because swinging it up from downward rest to the upright equilibrium strictly requires large nonlinear motion before a local stabilizer can become effective.
    We develop two encrypted realizations that differ in how they divide the computation between the client and the server.

    In the first, the client evaluates the original nonlinear functions and delegates only the encrypted inner product of the resulting features and the controller coefficients.
    In the second, the server uses polynomial approximations to evaluate the nonlinear input and the raw controller-state update on encrypted data.
    The server circuit exploits the polynomial structure of the controller.
    At each sample, the trusted client limits and re-encrypts the retained state, allowing repeated evaluation with a fixed multiplicative depth and without server-side bootstrapping.
    \label{txt:fixed_depth_design} Both realizations are implemented using the CKKS scheme and experimentally evaluated on the physical pendulum over the full task from automatic swing-up to continuous upright holding.
    We use these experiments to assess their control performance, numerical accuracy, and processing time.
    To our knowledge, this study provides the first reported hardware demonstration of rotary inverted-pendulum swing-up from downward rest followed by upright stabilization using homomorphically evaluated nonlinear control.
    \label{txt:hardware_novelty}

    The main contributions of this study are listed below.
    \begin{enumerate}[label=(C\arabic*),leftmargin=2.7em,itemsep=0.2em]
        \item
        We construct two encrypted realizations of a rotary inverted-pendulum controller that continuously performs nonlinear swing-up and local upright stabilization.
        One delegates only an encrypted inner product after client-side nonlinear feature evaluation, whereas the other additionally delegates the nonlinear input calculation and the raw controller-state update.

        \item
        We develop a polynomial representation for server-side evaluation within the depth budget of leveled CKKS at 128-bit security.
        We separate the effects of polynomial approximation, arithmetic error, and state-update order and derive a local stability condition that accounts for processing delay.

        \item
        Through hardware experiments at 60~Hz, we evaluate both realizations over the complete control task and quantify their processing times and numerical errors.
        We identify that for server-side nonlinear evaluation, encryption and decryption constitute the dominant processing bottleneck, whereas polynomial approximation serves as the primary source of control-input error.
    \end{enumerate}

    The remainder of this paper is organized as follows.
    Section~\ref{sec:system} defines the plant and the discrete-time control law that blends swing-up and stabilization.
    Section~\ref{sec:architectures} develops the polynomial approximations and encrypted implementations and analyzes their control effects.
    Section~\ref{sec:methods} describes the hardware and numerical evaluation methods, while Section~\ref{sec:results} presents the control, timing, error, and communication results.
    Finally, Section~\ref{sec:discussion} discusses the implications and limitations of these results, and Section~\ref{sec:conclusion} concludes the paper.

\section{Rotary Inverted Pendulum Control System}\label{sec:system}

    This section defines the pendulum model, the swing-up and stabilization law, and the architecture for outsourcing its computation.

    \subsection{Rotary Inverted Pendulum}\label{subsec:pendulum}

\begin{figure}[t]
            \centering
            \begin{subfigure}[b]{\linewidth}
                \centering
                \includegraphics[width=0.71\linewidth]{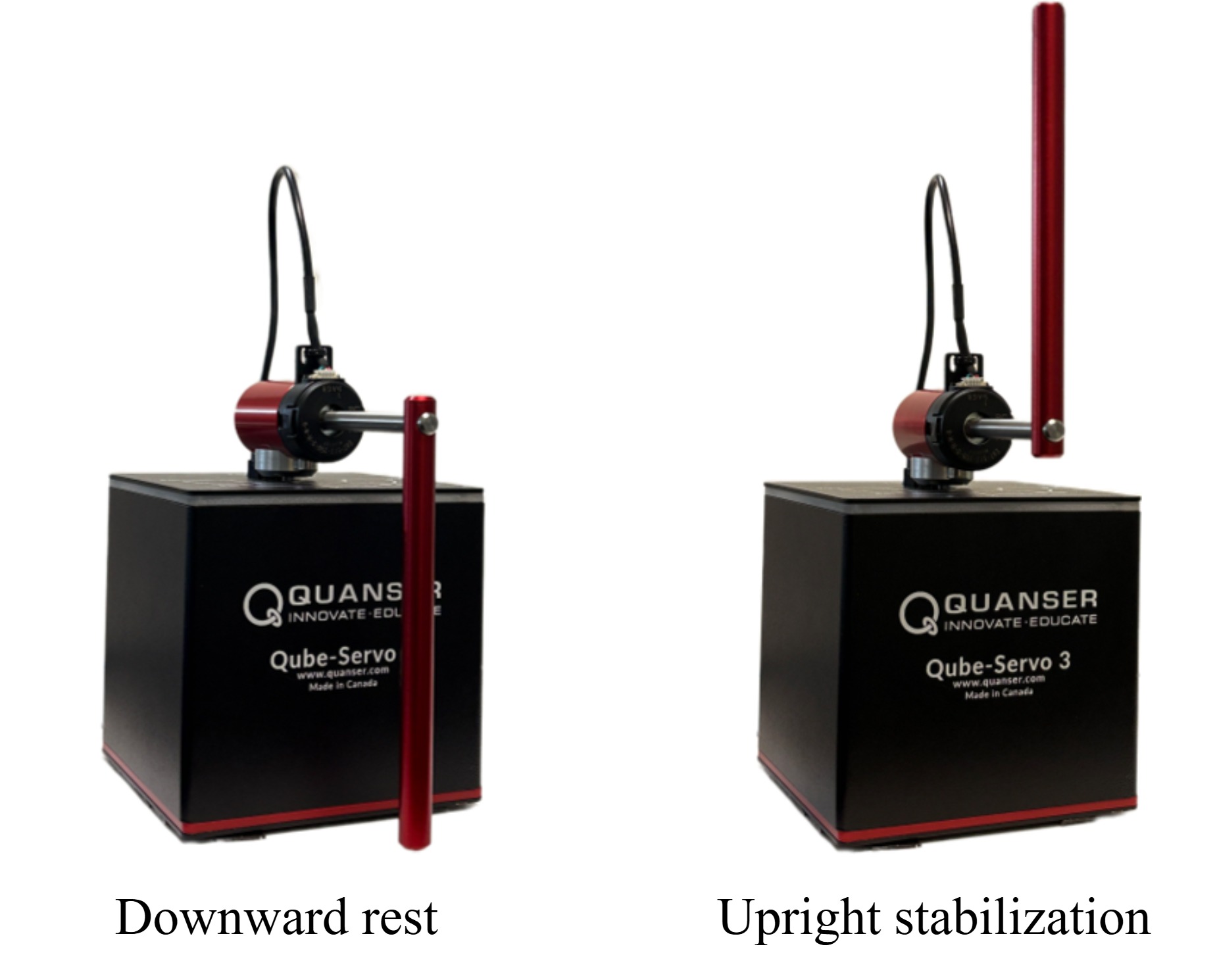}%
                \caption{Quanser Qube-Servo 3 with an inverted-pendulum module and encoders.}
                \label{fig:qube_photo}
            \end{subfigure}
            \par\medskip
            \begin{subfigure}[b]{\linewidth}
                \centering
                \includegraphics[width=0.71\linewidth]{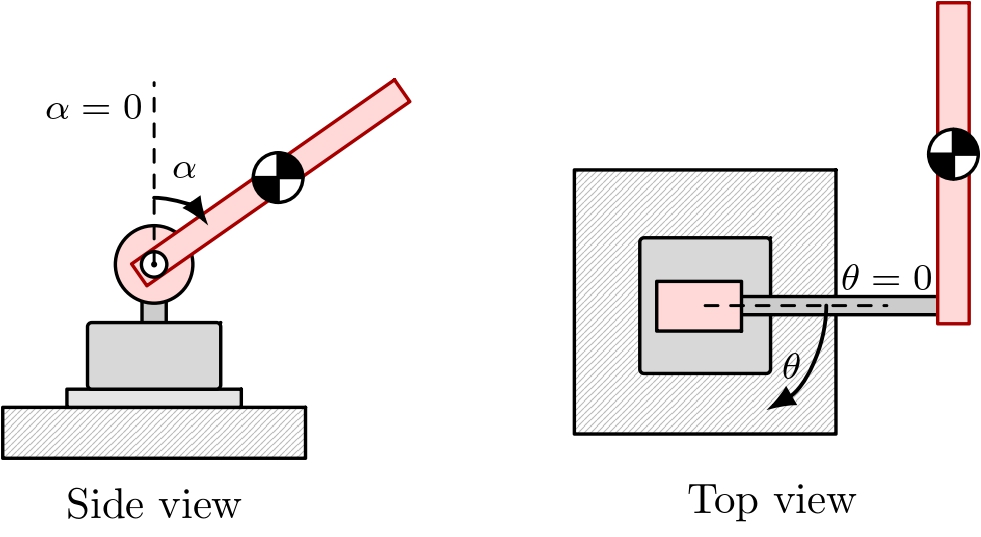}
                \caption{Degrees of freedom and coordinate definitions.}
                \label{fig:qube_coordinates}
            \end{subfigure}
            \caption{Rotary inverted-pendulum apparatus and coordinates.}
            \label{fig:apparatus}
        \end{figure}

        Fig.~\ref{fig:apparatus} shows the rotary inverted pendulum and its coordinates.
        Let $\theta$ and $\alpha$ denote the arm and pendulum angles, represented in $(-\pi,\pi]$, with $\alpha=0$ upright.
        For $q=[\theta,\alpha]^{\mathsf T}$, the continuous-time dynamics are
        \begin{equation}
            M(q)\ddot q+C(q,\dot q)\dot q+G(q)+F(\dot q)=Bu.
            \label{eq:plant}
        \end{equation}
        Here, $\dot q$ and $\ddot q$ are the angular velocities and accelerations, respectively, and $u$ is the commanded motor voltage.
        The terms $M,C,G,F,$ and $B$ describe the inertia, Coriolis and centrifugal effects, gravity, velocity-dependent resistance, and the input mapping, respectively.

    \subsection{Control Law}\label{subsec:control_law}

        Our control objective is to swing the pendulum up from downward rest and hold it upright, subject to voltage and arm-angle limits.

        The plant continues moving while the measured angles and angular velocities are processed, encrypted, evaluated by the server, and decrypted.
        Consequently, feedback based solely on these measurements neglects the motion that occurs before the new input takes effect.
        We use predicted angles $\hat q_k$ and angular velocities $\hat{\dot q}_k$ to account for this delay.
        We represent the predicted and measured angles on the same interval $(-\pi,\pi]$.
        The prediction model and horizon are specified in Section~\ref{subsec:prediction}.

        At sampling step $k$, write the predicted angles and angular velocities as $\hat q_k=[\hat\theta_k,\hat\alpha_k]^{\mathsf T}$ and $\hat{\dot q}_k=[\hat{\dot\theta}_k,\hat{\dot\alpha}_k]^{\mathsf T}$, respectively.
        Before encryption, we map the variables used by the nonlinear controller to $[-1,1]$.
        Scaling alone does not prevent large excursions.
        We therefore apply clipping to restrict values to the design range.
        This limits the magnitude of their powers, fixes the interval for polynomial approximation, and manages the numerical range required for the CKKS encryption arithmetic \cite{Cheon2017}.
        For a scalar argument $z\in\mathbb{R}$ and clipping bound $b>0$, let $\sat_b(z)=\max(-b,\min(b,z))$.
        We then define the normalized pendulum angle $a_k$, arm-reference error $r_k$, arm angular velocity $v_k$, and pendulum angular velocity $\nu_k$ as
        \begin{equation}
            \begin{aligned}
                a_k&=\hat\alpha_k/\pi\in(-1,1], &
                r_k&=\sat_1\!\left(\frac{\hat\theta_k-\theta_{L,k}}{\Theta}\right),\\
                v_k&=\sat_1\!\left(\frac{\hat{\dot\theta}_k}{\Omega_\theta}\right), &
                \nu_k&=\sat_1\!\left(\frac{\hat{\dot\alpha}_k}{\Omega_\alpha}\right).
            \end{aligned}
            \label{eq:normalization}
        \end{equation}
        Here, $\theta_{L,k}$ denotes the arm-angle reference at sampling step $k$ and is provided and latched locally.
        The positive constants $\Theta$, $\Omega_\theta$, and $\Omega_\alpha$ denote the scaling parameters for the arm-angle error, arm angular velocity, and pendulum angular velocity, respectively.

        \subsubsection{Energy-Based Swing-Up}\label{subsec:swingup_law}

            The swing-up control follows the energy-based principle proposed in \cite{Astrom2000}.
            Assuming a uniform pendulum of length $L$ and gravitational acceleration $g$, we define the normalized energy-deviation signal as
            \begin{equation}
                e_k=c_\omega\nu_k^2+P_C(a_k),\qquad
                P_C(a)=\frac{\cos(\pi a)-1}{2},
                \label{eq:energy}
            \end{equation}
            where $c_\omega=L\Omega_\alpha^2/(6g)$.
            Speed clipping keeps this signal bounded even when the angular velocity exceeds the design range.
            We modify this energy-based feedback by introducing a held error $h_k$, which is updated primarily near the turning points where the pendulum speed is small:
            \begin{equation}
                \begin{aligned}
                    \rho_k&=\left[1-\sat_1\!\left(\frac{\hat{\dot\alpha}_k}{\Omega_h}\right)^2\right]^4,\\
                    h_{k+1}^{\mathrm{raw}}&=h_k+\rho_k(e_k-h_k),\\
                    h_{k+1}&=\sat_{\bar h}(h_{k+1}^{\mathrm{raw}}).
                \end{aligned}
                \label{eq:energy_hold}
            \end{equation}
            The scale $\Omega_h>0$ sets the speed range of the update.
            The value $\rho_k$ approaches one at a turning point and zero at higher speeds.
            For the input calculation, define $h_k^\sharp=\sat_{\bar h}(s_hh_k)$ with $s_h,\bar h>0$.
            The resulting swing-up input is
            \begin{equation}
                \begin{aligned}
                    u_{\mathrm{energy},k}&=k_E\sigma(\nu_k)h_{k+1}^\sharp\cos(\pi a_k),\\
                    \sigma(\nu)&=\sat_1(2\nu).
                \end{aligned}
                \label{eq:energy_input}
            \end{equation}
            Here, $k_E>0$ is the energy-feedback gain, and $\sigma$ weights the feedback action according to the pendulum's direction and speed.
            While this control law uses the newly updated held value, the server-evaluated realization alters this update order, as detailed in Section~\ref{subsec:polynomial_server}.

        \subsubsection{Local Stabilization}\label{subsec:stabilization_law}

            For the region near the upright position, we design a discrete-time linear-quadratic regulator (LQR) by linearizing the plant dynamics \eqref{eq:plant} around the upright equilibrium and discretizing the result with a sampling period of $T_s$.
            The feedback minimizes the quadratic cost
            \begin{equation}
                J_{\mathrm L}=\sum_{j=0}^{\infty}\left(
                \begin{bmatrix}q_j^{\mathsf T}&\dot q_j^{\mathsf T}\end{bmatrix}
                Q_{\mathrm L}\begin{bmatrix}q_j\\\dot q_j\end{bmatrix}
                +R_{\mathrm L}u_j^2\right).
                \label{eq:lqr_cost}
            \end{equation}
            The weighting matrices $Q_{\mathrm L}\succeq0$ and $R_{\mathrm L}>0$ penalize state deviations from the upright equilibrium and the control input voltage, respectively.
            Solving the associated discrete-time algebraic Riccati equation yields the feedback gain matrix $K$.
            Within the local design region, the input is
            \begin{equation}
                u_{\mathrm{LQR},k}=K\begin{bmatrix}\hat q_k\\\hat{\dot q}_k\end{bmatrix}.
                \label{eq:lqr_input}
            \end{equation}
            In our implementation, the coordinates used in \eqref{eq:lqr_input} are constrained within the LQR design region, and their packing scales are absorbed into the encrypted gain.
            To suppress residual arm motion and pendulum oscillation, we add velocity feedback with nonnegative gains $k_d,k_{d2},k_b$, which are tuned separately from the LQR weights.
            With a fixed arm reference and inactive limiting operations, the local linear feedback becomes
            \begin{equation}
                \tilde u_{\mathrm{lin},k}^\star
                =u_{\mathrm{LQR},k}-(k_d+k_{d2})\hat{\dot\theta}_k-k_b\hat{\dot\alpha}_k.
                \label{eq:local_control}
            \end{equation}

        \subsubsection{Transition from Swing-Up to Stabilization}\label{subsec:transition}

            To ensure a smooth transfer of control without abrupt command changes, the swing-up and stabilization inputs are continuously blended based on the pendulum angle, following the principle established in \cite{Astrom2008}.
            The blending functions are
            \begin{equation}
                \begin{aligned}
                    w(a)&=(1-a^2)^8, & \beta(a)&=(1-a^2)^2,\\
                    d(a)&=\{1-w(a)\}\cos(\pi a).
                \end{aligned}
                \label{eq:gates}
            \end{equation}
            The weight $w$ activates the local stabilization near the upright position, while its complement, $1-w$, suppresses the energy injection in that region.
            The function $d$ combines this suppression weight with the cosine factor of \eqref{eq:energy_input}, while $\beta$ determines the weight of the arm damping.
            Combining the swing-up, stabilization, and auxiliary feedback terms gives the pre-saturation input
            \begin{align}
                \tilde u_k^\star={}&w(a_k)u_{\mathrm{LQR},k}
                +\{1-w(a_k)\}u_{\mathrm{energy},k} \nonumber\\
                &-\bigl[k_{w1}\{1-w(a_k)\}+k_{w2}\bigr]\Theta^3r_k^3 \nonumber\\
                &-\bigl[k_d\beta(a_k)+k_{d2}\bigr]\Omega_\theta v_k \nonumber\\
                &-k_bw(a_k)\Omega_\alpha\nu_k.
                \label{eq:smooth_law}
            \end{align}
            The nonnegative gains $(k_{w1},k_{w2})$ dictate the weight of the cubic feedback directed toward the arm reference.
            These restoring and damping terms are apparatus-specific additions to the standard swing-up and blending strategies.
            At the upright position, $w=\beta=1$ and $d=0$, thereby recovering the local linear feedback \eqref{eq:local_control} to first order.
            Note that the convergence proof provided in \cite{Astrom2008} does not directly cover these additional terms, state predictions, and saturation effects.

    \subsection{Control Architecture}\label{subsec:system_architecture}

\begin{figure}[t]
            \centering
            \includegraphics[width=\linewidth]{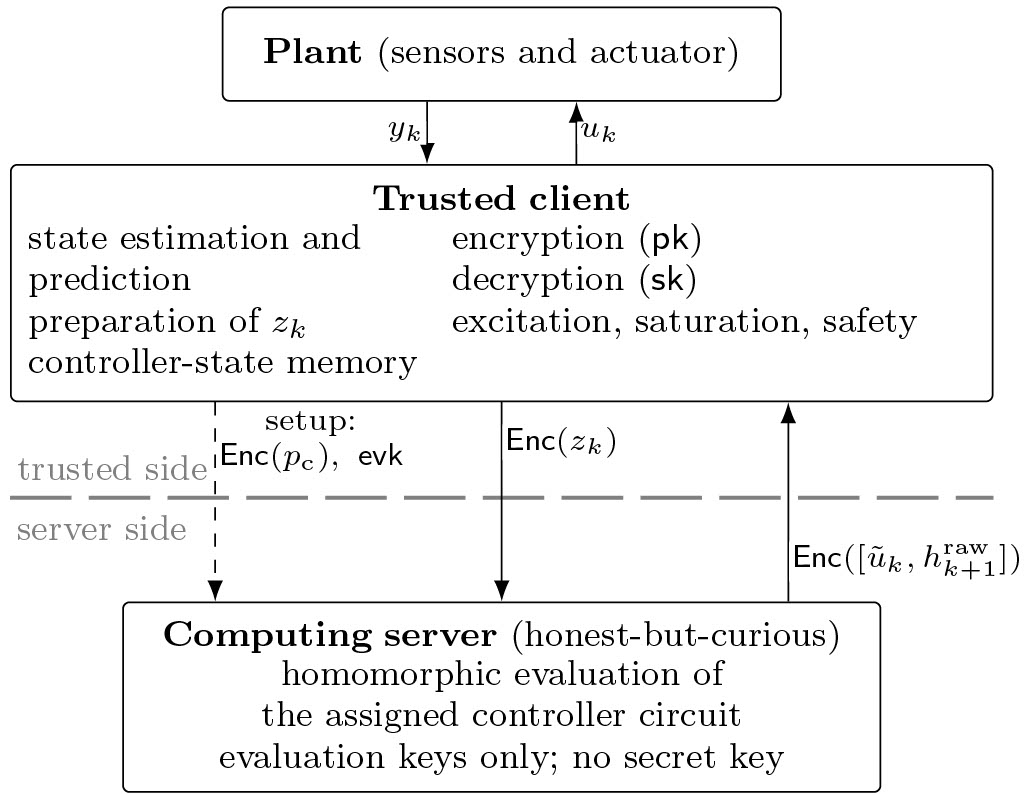}
            \caption{Client--server data flow. The client retains the secret key and controller state. The server uses encrypted gains and evaluation keys supplied during setup. The input and optional raw state update share one returned ciphertext.}
            \label{fig:dataflow}
        \end{figure}

        The client estimates the state from measurements $y_k$ and uses the previous input $u_{k-1}$ to predict the state at actuation.
        It then prepares the vector $z_k$ for encrypted evaluation from the predicted state and the held energy (Fig.~\ref{fig:dataflow}).
        Using the encrypted gains and evaluation keys received during the initial setup, the server evaluates each encrypted $z_k$ and returns the pre-saturation input along with any designated state updates.
        The client then decrypts these outputs, applies saturation limits and safety supervision, actuates the plant, and retains the updated controller state for the next time step.

        In this study, we consider a scenario in which the client outsources controller computation to a semi-honest (honest-but-curious) server that follows the specified protocol but attempts to learn the client's private information from the received data.
        In addition to the untrusted server, we also consider an eavesdropper on the communication links.
        To protect private information against these adversaries, transmitted data are encrypted using the CKKS scheme, which satisfies indistinguishability under chosen-plaintext attacks (IND-CPA).
        Decrypted plaintext values and decryption errors remain at the trusted client and are not disclosed to the server, consistent with the security requirements of approximate HE \cite{LiMicciancio2021}.

        Protection against active attacks such as falsification, replay, and denial of service is outside the scope of this study.

\section{Encrypted Controller Implementation}\label{sec:architectures}

    The controller combines polynomial operations with functions that CKKS encryption cannot evaluate directly.
    We first describe the encrypted operations and polynomial approximations used for server-side evaluation.
    We then present the two implementations and analyze their effects on control.

    \subsection{Computation over CKKS Encryption}\label{subsec:he}

        CKKS encryption is a ring-learning-with-errors (RLWE)-based encryption scheme that supports approximate vector arithmetic \cite{Cheon2017}.
        Ciphertext components belong to
        \begin{equation}
            R_Q=\Z_Q[X]/(X^N+1),
            \label{eq:ckks_ring}
        \end{equation}
        where $Q$ is the ciphertext modulus and $N$ is a power-of-two ring dimension.
        The CKKS encoding scheme packs up to $N/2$ complex values at a scale $\Delta>0$, where real-valued data are encoded with zero imaginary parts.
        Let $\mathsf{pk}$ and $\mathsf{sk}$ denote the public key and secret key, respectively.
        If we subsume the encoding and decoding steps into the encryption and decryption processes, the operations on ciphertexts $c_j=\mathsf{Enc}_{\mathsf{pk}}(z_j)$ satisfy
        \begin{equation}
            \begin{aligned}
                \mathsf{Dec}_{\mathsf{sk}}(c_1\oplus c_2)&\simeq z_1+z_2,\\
                \mathsf{Dec}_{\mathsf{sk}}(c_1\otimes c_2)&\simeq z_1\odot z_2,
            \end{aligned}
            \label{eq:he_operations}
        \end{equation}
        where $\oplus$ and $\otimes$ denote homomorphic addition and ciphertext--ciphertext multiplication, respectively, and $\odot$ denotes the elementwise product of the underlying plaintext vectors.
        The symbol $\simeq$ denotes equality up to encoding and approximate arithmetic errors.
        Evaluation keys $\mathsf{evk}$ enable relinearization and slot rotations, which are combined with homomorphic additions and multiplications to evaluate packed inner products.
        Specifically, relinearization bounds the ciphertext size after multiplication, while rescaling reduces the encoded scale and the ciphertext modulus via rounding to permit subsequent operations \cite{Cheon2017}.
        The multiplicative depth counts the number of sequentially dependent multiplications along the longest calculation path \cite{Schlueter2024}.
        Achieving greater depth or precision requires a larger initial modulus and, potentially, a larger ring dimension $N$ to maintain a fixed security level \cite{Bossuat2025}.
        We use leveled HE with a fixed depth and no bootstrapping.

    \subsection{Polynomial Representation of the Controller}\label{subsec:polynomial}

        The raw state update in \eqref{eq:energy_hold} and input law \eqref{eq:smooth_law} can be evaluated over encrypted data on the server provided their nonlinear functions are represented by polynomials.
        The gates $w$, $\beta$, and $\rho_k$ already have this polynomial form in terms of the prepared input variables.
        Evaluating $w$ requires four successive squarings starting from $a$.
        Consequently, only $P_C, d,$ and $\sigma$ require polynomial approximation.
        To this end, we employ degree-8 even polynomials ($\widehat P_C, \widehat d$) and a degree-3 odd polynomial ($\widehat\sigma$).
        Note that approximating $d=(1-w)\cos(\pi a)$ as a single function avoids an extra homomorphic multiplication between $1-w$ and an independently approximated cosine.

\begin{figure}[t]
            \centering
            \begin{subfigure}[b]{\linewidth}
                \centering
                \includegraphics[width=\linewidth]{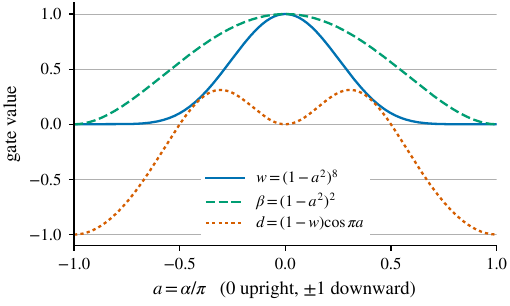}%
                \caption{$w=(1-a^2)^8$, $\beta=(1-a^2)^2$, and $d=(1-w)\cos(\pi a)$.}
            \end{subfigure}
            \vspace{-1.5mm}
            \begin{subfigure}[b]{\linewidth}
                \centering
                \includegraphics[width=\linewidth]{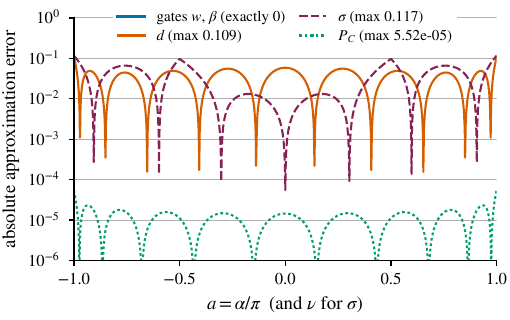}%
                \caption{Absolute errors on the 2048-point fitting grid. The zero fitting errors of $w$ and $\beta$ are omitted from the logarithmic axis.}
            \end{subfigure}
            \caption{Blending functions and polynomial-approximation errors.}
            \label{fig:gate_approximation}
        \end{figure}

        Fig.~\ref{fig:gate_approximation} shows the blending functions and their approximation errors.
        These fits are obtained using unweighted least squares in parity-constrained monomial bases, evaluated at 2048 equally spaced points across the interval $[-1,1]$, including the endpoints.
        This fitting process does not constrain $\widehat\sigma$ to the $[-1,1]$ range.
        We denote the resulting polynomial input in exact arithmetic by $\tilde u_k^P$.

    \subsection{Two Encrypted Controller Realizations}\label{subsec:encrypted_nonlinear}

\begin{figure}[t]
            \centering
            \begin{subfigure}[b]{\linewidth}
                \centering
                \includegraphics[width=0.8\linewidth]{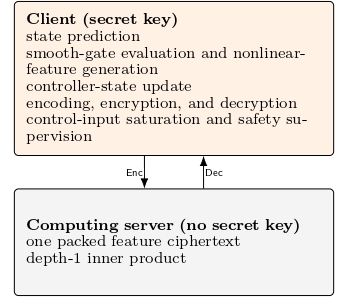}%
                \caption{\EFHEC\ (depth 1).}
            \end{subfigure}
            \begin{subfigure}[b]{\linewidth}
                \centering
                \includegraphics[width=0.8\linewidth]{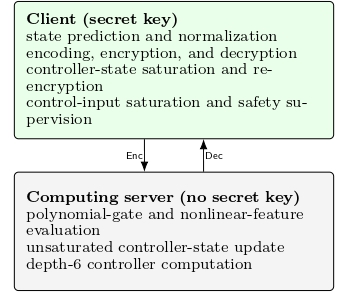}%
                \caption{\CFHEC{} (depth 6).}
            \end{subfigure}
            \caption{Client and server computations in \EFHEC{} and \CFHEC{}. The realizations use encrypted inner-product evaluation or polynomial input and controller-state evaluation.}
            \label{fig:architectures}
        \end{figure}

        Fig.~\ref{fig:architectures} illustrates the two controller realizations, designated as \EFHEC{} and \CFHEC{}, based on which calculations are delegated to the server.
        Both derive from the continuously blended control law, but they differ in the nonlinear functions evaluated, the held value used to compute the input, and the allocation of computation.
        Prediction and safety supervision remain local to the client.

        \subsubsection{\EFHEC}\label{subsec:inner_product}

            In \EFHEC{}, the client locally updates the held energy and evaluates the nonlinear features that multiply each gain in \eqref{eq:smooth_law}, utilizing the newly updated value $h_{k+1}^\sharp$.
            The client packs and encrypts these features into a single ciphertext, which it then transmits to the server.
            Using the encrypted gains and evaluation keys supplied during the initial setup, the server multiplies the incoming features by the corresponding gains and sums the resulting products via slot rotations and homomorphic additions.
            The server then returns the encrypted pre-saturation input to the client for decryption and actuation.
            This inner-product evaluation circuit requires a multiplicative depth of only one.
            Because this realization computes the target nonlinear functions directly at the client in plaintext, its resulting input differs from the exact ideal input $\tilde u_k^\star$ solely due to the error induced by CKKS encryption.

        \subsubsection{\CFHEC}\label{subsec:polynomial_server}

            In contrast, \CFHEC{} delegates both the nonlinear polynomial evaluations and the unsaturated energy update to the server.
            Here, the client encrypts the prepared angles and angular velocities, LQR coordinates, and the currently held values ($h_k$ and $h_k^\sharp$).
            Using encrypted gains and evaluation keys, the server evaluates the polynomials and returns $\tilde u_k^P$ and $h_{k+1}^{\mathrm{raw}}$ in separate slots of one ciphertext.
            The client decrypts both outputs, limits the state and input, and re-encrypts the retained state for the next step.
            \label{txt:returned_ciphertext} Re-encryption restores the ciphertext levels needed for the next sample.

            Using $h_{k+1}^\sharp$ makes the input calculation depend on the state update.
            Including output masks, the tested circuits require depth 8 without state saturation, 10 with a cubic approximation to saturation, and 11 with a degree-5 or degree-7 approximation.
            Under the modulus settings in Section~\ref{subsec:ckks_implementation}, all four variants increase the smallest tested ring dimension for 128-bit security from $N=16{,}384$ to $32{,}768$.
            We instead use the previous held value $h_k^\sharp$ in \eqref{eq:energy_input} and group the energy term as $\widehat d(a_k)\,[\widehat\sigma(\nu_k)(k_Eh_k^\sharp)]$.
            The server can then evaluate the input and raw update in parallel.
            Specifically, levels 1 through 3 form the necessary monomials.
            Level 4 completes the blending gates and degree-8 polynomials.
            Level 5 constructs the control terms and the energy update.
            Level 6 applies masks to the output slots to facilitate joint decryption.
            Consequently, both outputs can be computed within a total multiplicative depth of 6.
            \label{txt:depth_result} The offline accuracy tests in Section~\ref{subsec:timing_measurement} use the same update order in the plaintext reference to isolate CKKS error.

    \subsection{Implementation Analysis}\label{subsec:analysis}

        \subsubsection{Update Order}\label{subsec:order_analysis}
            To isolate the effect of the update order, let $H(h)=\sat_{\bar h}(s_hh)$ and write $\tilde u_k^{\star,+}$ and $\tilde u_k^{\star,-}$ for the exact-function inputs using the updated and previous held states, respectively.
            For identical plant and controller states, their difference $\Delta u_k=\tilde u_k^{\star,+}-\tilde u_k^{\star,-}$ is
            \begin{equation}
                \Delta u_k=k_Ed(a_k)\sigma(\nu_k)
                [H(h_{k+1})-H(h_k)].\label{eq:order_difference}
            \end{equation}
            Since $h_k$ is already saturated, the nonexpansiveness of saturation and $0\leq\rho_k\leq1$ give
            \begin{equation}
                |\Delta u_k|\leq k_E|d(a_k)\sigma(\nu_k)|
                \min\{2\bar h,s_h\rho_k|e_k-h_k|\}.\label{eq:order_bound}
            \end{equation}
            Thus, for a given state and a fixed set of nonlinear functions, the update order changes the input but leaves the held-state recurrence unchanged.
            At the upright equilibrium, both $\sigma(0)$ and $H(h_{k+1})-H(h_k)$ vanish, so their product has no first-order term.
            Thus, with the nonlinear functions, delay, and predictor fixed, the update order alone leaves the upright linearization unchanged.
            \label{txt:order_local_conclusion} The effect of the update order on the nonlinear transient is evaluated in Section~\ref{subsec:numerical_results}.

        \subsubsection{Approximation Error}\label{subsec:error_analysis}
            To quantify the effect of polynomial approximation, let $\epsilon_d$, $\epsilon_\sigma$, and $\epsilon_C$ denote the maxima of $|\widehat d-d|$, $|\widehat\sigma-\sigma|$, and $|\widehat P_C-P_C|$ on $[-1,1]$, respectively.
            For identical plant features and the same held state, the bounds $|d|,|\sigma|\leq1$ imply
            \begin{equation}
                |\tilde u_k^P-\tilde u_k^{\star,-}|\leq
                k_E\bar h(\epsilon_d+\epsilon_\sigma+\epsilon_d\epsilon_\sigma).
                \label{eq:poly_input_bound}
            \end{equation}
            Interval branch-and-bound calculations with outward rounding give $\epsilon_d\leq0.1093$, $\epsilon_\sigma\leq0.1167$, and $\epsilon_C\leq5.53\times10^{-5}$, yielding a conservative bound of $1.01$ V on the instantaneous input error.
            \label{txt:approx_bounds}

            To examine how approximation error propagates through the controller state for a common sequence of plant features, let $\delta h_k=h_k^P-h_k^\star$ denote the difference between the retained states of the polynomial and exact-function recursions.
            Then
            \begin{equation}
                |\delta h_{k+1}|\leq(1-\rho_k)|\delta h_k|
                +\rho_k\epsilon_C+|\eta_{h,k}|,\label{eq:hold_error_bound}
            \end{equation}
            where $\eta_{h,k}$ is the arithmetic perturbation in the raw update.
            For the same plant features, the retained-state difference adds at most $k_E(1+\epsilon_d)(1+\epsilon_\sigma)s_h|\delta h_k|$ to the right-hand side of \eqref{eq:poly_input_bound}.
            The contribution of the previous state error is attenuated when $\rho_k>0$.
            Re-encryption restores ciphertext levels but does not remove the retained numerical error.
            These common-state bounds do not by themselves bound differences between closed-loop trajectories.
            \label{txt:common_state_bound}

        \subsubsection{Local Stability}\label{subsec:local_stability}
            Near the upright equilibrium, consider the smooth sampled map $\xi_{k+1}=F_{t_d,\tau}(\xi_k)+\eta_k$.
            The state $\xi$ includes the plant state, previous angle measurements, velocity-filter state, input history, and held energy.
            For a fixed processing delay $t_d=\widetilde t_{\mathrm{proc}}$, the predictor in Section~\ref{subsec:prediction} sets the horizon to $\tau=t_d+T_s/2$ according to \eqref{eq:prediction}.
            The map $F_{t_d,\tau}$ describes the matching plaintext controller and plant.
            The perturbation $\eta_k$ captures the one-step effect of CKKS errors in the input and raw update.

            We fix the reference and assume inactive limits and no startup excitation.
            We omit deadband, quantization, the $10^{-9}$ threshold in Section~\ref{subsec:timing_measurement}, and Coulomb friction in both the plant and the predictor.
            At the upright equilibrium $\xi^\star$, define the state deviation $\delta\xi_k=\xi_k-\xi^\star$ and the Jacobian $J(t_d,\tau)=D_\xi F_{t_d,\tau}(\xi^\star)$.
            If $J$ is Schur, meaning that its spectral radius $r(J)<1$, there exists a unique positive-definite matrix $P$ satisfying $J^{\mathsf T}PJ-P=-I$.
            In a sufficiently small neighborhood, the higher-order terms can be absorbed into the negative quadratic term.
            The resulting Lyapunov estimate yields, for sufficiently small initial deviations and sufficiently small bounded perturbations,
            \begin{equation}
                \|\delta\xi_k\|\leq C\mu^k\|\delta\xi_0\|
                +\gamma\sup_{j<k}\|\eta_j\|,\quad 0<\mu<1,
                \label{eq:local_iss}
            \end{equation}
            for some positive constants $C$ and $\gamma$, consistent with discrete-time input-to-state stability \cite{JiangWang2001}.
            \label{txt:local_condition} This bound excludes swing-up and nonsmooth actuator effects.
            Section~\ref{subsec:numerical_results} tests the Schur condition for the implemented delay and predictor settings.

\section{Experimental Setup}\label{sec:methods}

    The experiments assess whether each encrypted realization supports the complete control task and quantify its processing time and numerical accuracy.
    The hardware experiments compare the two designs as implemented, whereas the numerical experiments isolate the effects of polynomial approximation and update order.
    \label{txt:comparison_scope} We describe the apparatus, predictor, controller settings, and cryptographic profiles before specifying the hardware and numerical tests.

    \subsection{Apparatus and State Prediction}\label{subsec:prediction}

        The experimental apparatus is a Quanser Qube-Servo 3 equipped with an inverted-pendulum module and encoders \cite{QuanserQubeServo3}.
        To estimate the future state, the nonlinear predictor integrates the plant dynamics \eqref{eq:plant}, incorporating motor and friction effects using the parameters listed in Table~\ref{tab:predictor_parameters}.

        \begin{table}[t]
            \centering\footnotesize
            \caption{Parameters of the nonlinear prediction model.}
            \label{tab:predictor_parameters}
            \setlength{\tabcolsep}{3pt}
            \begin{tabularx}{\linewidth}{@{}lX@{}}
                \toprule
                Parameter & Value \\
                \midrule
                Pendulum mass $m_p$ & 0.024 kg \\
                Pendulum length $L$ & 0.1257 m \\
                Pendulum damping $b_p$ & $2.25\times10^{-4}$ N$\cdot$m$\cdot$s/rad \\
                Arm length $L_r$ & 0.085 m \\
                Arm inertia $J_r$ & $2.3\times10^{-4}$ kg$\cdot$m$^2$ \\
                Arm damping $b_r$ & $10^{-4}$ N$\cdot$m$\cdot$s/rad \\
                Arm Coulomb friction & 0.0061 N$\cdot$m \\
                Motor torque coefficient $k_t$ & 0.0914 N$\cdot$m/A \\
                Motor resistance $R_m$ & 8.4 $\Omega$ \\
                Back-emf coefficient $k_m$ & 0.042 V$\cdot$s/rad \\
                Gravity $g$ & 9.81 m/s$^2$ \\
                Friction regularization $\epsilon_v$ & 0.05 rad/s \\
                \bottomrule
            \end{tabularx}
        \end{table}

        The prediction horizon accounts for both the computation time and the effect of holding each command between samples.
        Using the sampling period $T_s$ and the median processing time $\widetilde t_{\mathrm{proc}}$ (calibrated before each trial), we predict the future state as
        \begin{equation}
            \begin{bmatrix}\hat q_k\\\hat{\dot q}_k\end{bmatrix}
            =\Phi_{\widetilde t_{\mathrm{proc}}+T_s/2}(q_k,\dot q_k,u_{k-1}).
            \label{eq:prediction}
        \end{equation}
        Here, $\Phi$ represents the integration of \eqref{eq:plant} with the previous input $u_{k-1}$ held constant, computed via fourth-order Runge--Kutta steps of approximately 1 ms. The additional term $T_s/2$ approximates the zero-order hold effect as an equivalent delay.
        Note that this prediction horizon is fixed within a given trial rather than being updated dynamically from the measured sensor-to-actuator interval.

    \subsection{Controller Settings and Startup Excitation}\label{subsec:controller_settings}

        Table~\ref{tab:controller_parameters} lists the LQR weights and the remaining controller settings.
        For the physical coordinates entering \eqref{eq:lqr_input}, the corresponding signed feedback gain is $K=[-1.41328,-24.7495,-0.799283,-2.06944]$.
        When preparing this gain for encryption, the ciphertext packing process absorbs both the coordinate scales and the sign conventions.
        The previous input enters only the predictor in \eqref{eq:prediction}, so its direct feedback coefficient is zero.

        \begin{table}[t]
            \centering
            \caption{Controller parameters used in the experiments.}
            \label{tab:controller_parameters}
            \footnotesize
            \setlength{\tabcolsep}{3pt}
            \begin{tabularx}{\linewidth}{@{}lX@{}}
                \toprule
                Parameter & Value \\
                \midrule
                $Q_{\mathrm L}$ & $\operatorname{diag}(6.8,250,0.2,3.0)$ \\
                $R_{\mathrm L}$ & 0.75 \\
                $k_E$ & 4.0 V \\
                $(k_{w1},k_{w2})$ & $(1.0,0.06)$ V/rad$^3$ \\
                $(k_d,k_b,k_{d2})$ & $(0.40,0.40,0.05)$ V$\cdot$s/rad \\
                $c_\omega$ & 1.3347 \\
                $(s_h,\bar h)$ & $(5.0,1.05)$ \\
                $\Theta$ & 2.2 rad \\
                $(\Omega_\theta,\Omega_\alpha,\Omega_h)$ & $(30,25,35)$ rad/s \\
                LQR angle scales & $(2.2,0.08)$ rad for $(\theta,\alpha)$ \\
                LQR angular velocity scales & $(1.5,1.0)$ rad/s for $(\dot\theta,\dot\alpha)$ \\
                \bottomrule
            \end{tabularx}
        \end{table}

        When the pendulum is at downward rest, the zero angular velocity causes the energy injection term to vanish.
        A local excitation pulse is therefore required to initiate the swing-up \cite{Astrom2000}.
        This pulse, denoted as $u_{\mathrm{exc},k}$, applies 1.5 V for 0.25 s whenever the pendulum is near the bottom ($\bigl||\alpha_k|-\pi\bigr|<0.35$ rad) and nearly stationary ($|\dot\alpha_k|<0.3$ rad/s).
        The sign of the pulse alternates to prevent continuous pushing in one direction, and the trigger condition is re-evaluated after each pulse completes.
        Combined with the decrypted controller input $\tilde u_k$, the final commanded voltage applied to the actuator is
        \begin{equation}
            u_k=\sat_5(\tilde u_k+u_{\mathrm{exc},k}).
            \label{eq:actuator_input}
        \end{equation}

    \subsection{Cryptographic Parameters and Computing Platform}\label{subsec:ckks_implementation}

        The cryptographic profiles are tailored to support each controller computation at a specified security level.
        The profiles used for the hardware comparison use 16 slots, rotation keys for shifts of $\pm\{1,2,4,8\}$, and a ring dimension $N\in\{4096,8192,16{,}384\}$.
        To evaluate security, the multiplicative depth must account for all sequentially dependent, level-consuming products as well as the output masks.
        According to OpenFHE's \texttt{HEStd\_128\_classic} standard (which includes auxiliary moduli for hybrid key switching), a depth of 1 is secure for $N\geq8192$, and a depth of 6 is secure for $N=16{,}384$ \cite{Bossuat2025,OpenFHE2022}.
        Consequently, only these specific configurations are classified as providing a 128-bit security level, whereas profiles with smaller $N$ are used strictly for diagnostic purposes.

        For the depth-6 controller computation, we use a 45-bit first modulus and six 35-bit scaling moduli under OpenFHE's \texttt{FIXEDAUTO} mode.
        The nominal total is 255 bits.
        The realized $\log_2 Q$ and $\log_2(QP)$ are 256 and 376 bits, respectively, where $P$ is the auxiliary modulus for hybrid key switching.
        For the depth-1 controller computation, we use a 40-bit first modulus and 30-bit scaling moduli under OpenFHE's \texttt{FLEXIBLEAUTOEXT} scaling mode for $N\geq8192$ and the \texttt{FIXEDAUTO} mode for $N=4096$.
        Across all profiles, we employ hybrid key switching with a library-selected digit count, a uniform ternary secret key, and an error distribution with a Gaussian standard deviation of 3.19.

        \begin{figure*}[t]
            \centering
            \includegraphics[width=0.90\linewidth]{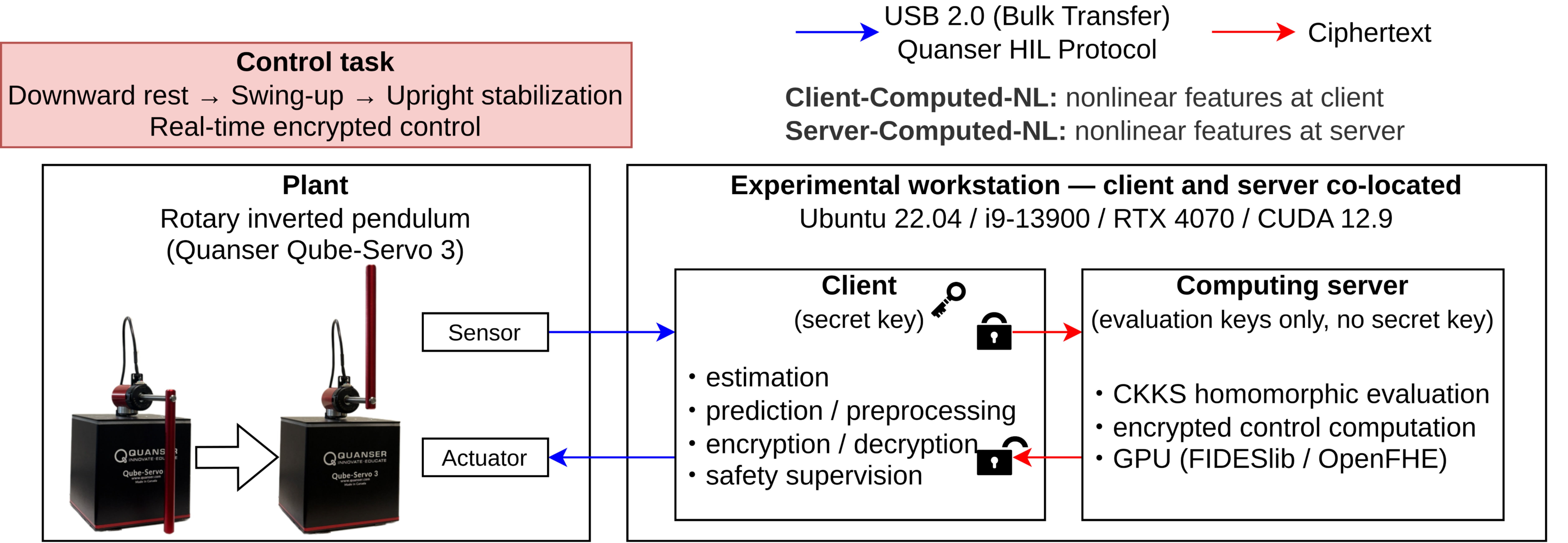}
            \caption{Hardware and computing setup. The pendulum connects to the client through the HIL interface over USB 2.0. Client and server share one workstation. Ciphertext arrows indicate logical exchange.}
            \label{fig:experimental_setup}
        \end{figure*}

        Fig.~\ref{fig:experimental_setup} illustrates the shared-workstation setup used for the hardware experiments.
        The cryptographic operations run on the GPU via FIDESlib \cite{FIDESlib2025}, supported by an adapted OpenFHE 1.5.1 backend \cite{OpenFHE2022}.
        The host workstation is equipped with an Intel Core i9-13900 CPU, an NVIDIA RTX 4070 GPU with 12 GB of memory, CUDA 12.9, and four OpenMP threads.
        Both the client-side encryption/decryption and the server-side homomorphic evaluations share this single GPU.

    \subsection{Processing Time and Input Error Evaluation}\label{subsec:timing_measurement}

        To verify whether the encrypted computation fits within the sampling period, we measure the processing time $t_{\mathrm{proc}}$ from the moment the estimated state becomes available to the recovery of the decrypted pre-saturation input.
        This measured duration encompasses state prediction, feature preparation, data packing, encryption, homomorphic evaluation, and decryption.
        Note that sensing, subsequent safety processing, actuator I/O operations, and network transport delays are excluded from $t_{\mathrm{proc}}$.

        We use a computer-generated swing-up trajectory for two benchmarks.
        At the minimum secure ring dimensions, we measure the mean, 99th percentile (P99), and maximum processing times (Table~\ref{tab:processing_time}).
        A separate sweep measures how the maximum varies with ring dimension (Fig.~\ref{fig:computational_results}(a)), using 150 warm-up steps and 200 timed steps per setting.
        \label{txt:benchmark_protocol} If a computational overrun occurs, the synchronous control loop holds the previous input and resynchronizes once the newly computed input is ready.
        For the \CFHEC{} implementation, the new input and the updated controller state are strictly committed together.

        To evaluate input accuracy, we use double-precision plaintext references that match each implementation's nonlinear functions and update order.
        For \EFHEC{}, we use 17 independent realizations of key generation and encryption, with 2000--100,000 sampled states per run.
        For \CFHEC{}, three runs use the same 2000 uniformly sampled states with $s_h=5.0$.
        \label{txt:accuracy_sessions} In this offline test, both the encrypted and reference controllers receive identical current states, previous inputs, and internal controller states.
        To avoid CKKS encoding failures for nearly zero vectors, entries with magnitude below $10^{-9}$ are set to zero in the client feature and coefficient vectors and the packed server input.
        The plaintext references use the same preprocessing.
        \label{txt:preprocessing} For \EFHEC, the difference between the decrypted output and the reference directly measures the error due to CKKS approximate computation.
        For \CFHEC, let $\tilde u_k^{\star,-}$ denote the exact-function input using the same previous held value $h_k^\sharp$ as the encrypted implementation.
        We use the unencrypted polynomial reference $\tilde u_k^P$ to decompose the total input discrepancy into two distinct error sources:
        \begin{equation}
            \tilde u_k-\tilde u_k^{\star,-}
            =\underbrace{\tilde u_k-\tilde u_k^P}_{e_{\mathrm{CKKS},k}}
            +\underbrace{\tilde u_k^P-\tilde u_k^{\star,-}}_{e_{\mathrm{poly},k}}.
            \label{eq:error_decomposition}
        \end{equation}
        Here, $e_{\mathrm{CKKS},k}$ denotes the CKKS arithmetic error, while $e_{\mathrm{poly},k}$ denotes the polynomial-approximation error.
        These errors are evaluated prior to any startup excitation or actuator saturation.
        This decomposition excludes the input difference due to the update order, defined in \eqref{eq:order_difference}.
        Furthermore, during the \CFHEC{} hardware trials, these error components are logged online, distinguishing between the regions inside and outside the upright stabilization band defined below.

    \subsection{Hardware Trial Protocol}\label{subsec:protocol}

        During the physical hardware trials, angular velocities are obtained from the board's digital tachometer outputs and passed through a first-order 15 Hz low-pass filter.
        Each trial commences only after the arm completes homing and the pendulum settles near downward rest.
        We test each encrypted implementation across three different ring dimensions, conducting 20 trials per dimension at a sampling period of $T_s=1/60$ s.
        Each trial allows up to 40 s for swing-up.
        Once the pendulum first enters the upright band ($|\alpha|<0.35$ rad), the trial continues for a prescribed 20 s observation window and then terminates, unless a safety stop occurs earlier.

        To ensure safe operation, the client enforces a strict $\pm 5$ V command limit and latches a complete stop if the arm exceeds an angle of $|\theta|>2.2$ rad, if 25 consecutive deadline misses occur, or if five consecutive invalid commands are received.
        Furthermore, safety thresholds trigger a zero-voltage output if the arm or pendulum angular velocities exceed 60 rad/s or 50 rad/s, respectively.
        At the hardware level, the motor driver applies 0.45 V of deadband compensation and relies on a 0.5 s communication watchdog.
        Finally, it should be noted that the logged inputs represent the calculated controller commands, rather than the physical voltages measured at the motor terminals.

    \subsection{Numerical Evaluation}\label{subsec:numerical_methods}
        With the identified parameters in Table~\ref{tab:predictor_parameters}, the simulated pendulum does not reach the upright region.
        To reproduce the swing-up observed in hardware, we calibrate the simulated plant by setting $k_t=0.10$ N$\cdot$m/A and $b_p=1.0\times10^{-4}$ N$\cdot$m$\cdot$s/rad.
        We retain the identified parameters for the controller and predictor.
        We model actuator compensation and apply the same 15~Hz filter to ideal velocities without tachometer noise.

        We compare exact and polynomial functions using either the updated or the previous held value.
        All four combinations use the same 400 seeds, zero processing delay, and $\tau=T_s/2$.
        We draw the initial arm angle and the pendulum's initial deviation from downward rest uniformly from $[-0.3,0.3]$ and $[-0.05,0.05]$ rad, respectively.
        We multiply the motor torque constant by a uniform factor in $[0.95,1.05]$ and the arm Coulomb friction and pendulum damping by uniform factors in $[0.75,1.25]$.
        Encoder noise also varies across seeds.

        To assess sensitivity to approximation error, we reuse the first 300 seeds with the previous held value and the same timing.
        For $f\in\{d,\sigma,P_C\}$, we scale the residual as $f_\lambda=f+\lambda(\widehat f-f)$.
        The cases $\lambda=0$ and $1$ reproduce the corresponding exact and polynomial trials.
        \label{txt:seed_subset}

        In the simulations, arrival speed is the magnitude of the filtered pendulum angular velocity at first entry into $|\alpha|<0.20$ rad.
        This region is narrower than the band that triggers hardware observation ($|\alpha|<0.35$ rad).
        We report the median over trials that reach the narrower region.
        This metric measures residual motion at entry and does not assess subsequent holding.

        For the local stability analysis, the plant, predictor, and LQR design use the identified parameters in Table~\ref{tab:predictor_parameters}.
        We check convergence of the finite-difference linearization in Section~\ref{subsec:local_stability} at a step of $10^{-5}$, disabling the $10^{-9}$ threshold to preserve small first-order terms.
        \label{txt:jacobian_setup}

\section{Experimental Results}\label{sec:results}

    First, the experimental trajectories demonstrate that encrypted computation can successfully support the complete control task.
    Subsequently, processing time, input-error, and payload measurements are evaluated to assess each realization, distinguishing 128-bit-secure operations from the smaller diagnostic profiles.

    \subsection{Swing-Up and Upright Holding}\label{subsec:hardware_swingup}

\begin{figure*}[t]
            \centering
            \begin{subfigure}[t]{0.49\textwidth}
                \centering
                \includegraphics[width=0.96\linewidth]{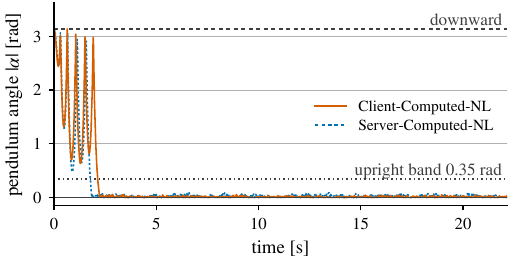}
                \caption{Absolute pendulum angle $|\alpha|$}
            \end{subfigure}
            \hfill
            \begin{subfigure}[t]{0.49\textwidth}
                \centering
                \includegraphics[width=0.96\linewidth]{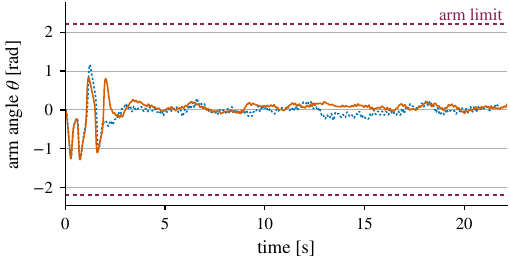}
                \caption{Arm angle}
            \end{subfigure}
            \par\medskip
            \begin{subfigure}[t]{0.49\textwidth}
                \centering
                \includegraphics[width=0.96\linewidth]{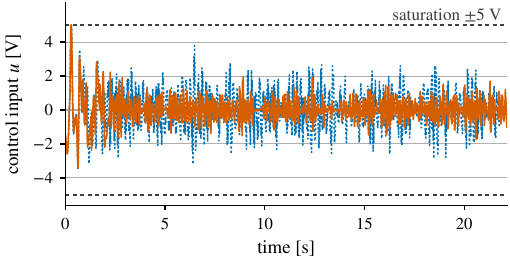}
                \caption{Control input}
            \end{subfigure}
            \hfill
            \begin{subfigure}[t]{0.49\textwidth}
                \centering
                \includegraphics[width=0.96\linewidth]{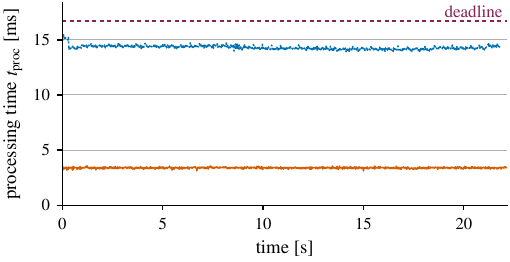}
                \caption{Online processing time}\label{fig:traj_tproc}
            \end{subfigure}
            \caption{Swing-up and upright holding at 60 Hz with minimum 128-bit-secure ring dimensions. All four panels show the same trial for each implementation.}
            \label{fig:trajectories}
        \end{figure*}

        Fig.~\ref{fig:trajectories} illustrates the automatic swing-up from downward rest and the subsequent upright holding, executed at a 60 Hz sampling rate.
        For each implementation, one successful trial is shown using its smallest 128-bit-secure ring dimension.
        We use $N=8192$ for \EFHEC{} and $N=16{,}384$ for \CFHEC{}.
        In both selected trials, the pendulum remained within the upright band throughout the observation window, and the arm remained within the $\pm 2.2$ rad limit.
        In \CFHEC{}, the server evaluated the nonlinear polynomial input and the raw held-energy state update on encrypted data throughout both control phases, while the client applied state saturation.

    \subsection{Processing Time}\label{subsec:realtime}

\begin{figure*}[t]
            \centering
            \begin{subfigure}[t]{0.49\textwidth}
                \centering
                \includegraphics[width=\linewidth]{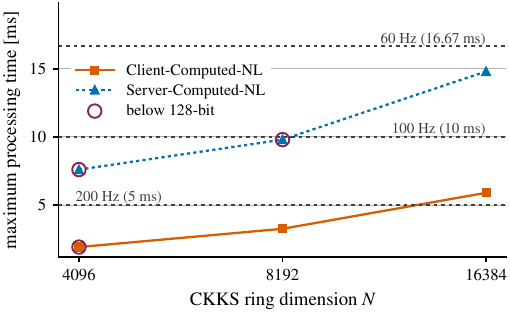}
                \caption{Maximum benchmark processing time versus ring dimension. Circled points are diagnostic profiles below 128-bit security.}
                \label{fig:feasible_rate}
            \end{subfigure}\hfill
            \begin{subfigure}[t]{0.49\textwidth}
                \centering
                \includegraphics[width=\linewidth]{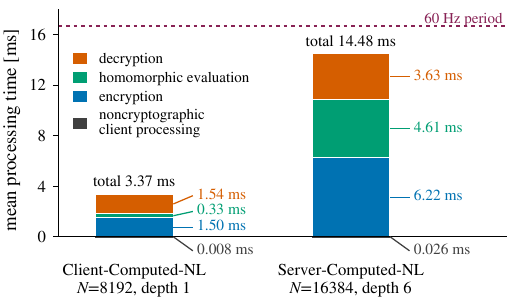}
                \caption{Mean processing time by stage in a separate trial for each implementation ($s_h=4.5$), with $N=8192$ for \EFHEC{} and $N=16{,}384$ for \CFHEC{}.}
                \label{fig:timing_breakdown}
            \end{subfigure}
            \caption{Processing-time scaling and the cost of server-side nonlinear evaluation.}
            \label{fig:computational_results}
        \end{figure*}

        Table~\ref{tab:processing_time} reports processing times at the minimum secure ring dimensions.
        Fig.~\ref{fig:computational_results}(a) shows the effect of ring dimension on the maximum processing time.
        Both maxima in Table~\ref{tab:processing_time} fall within the 16.67~ms period at 60~Hz.
        Excluding sensing, actuation, and network transport, the \EFHEC{} maximum also fits within the periods at 100 and 200~Hz.
        For \CFHEC{}, even the mean of 14.15~ms exceeds the periods at 80~Hz (12.5~ms) and 100~Hz (10~ms).
        We therefore conducted the hardware trials for both implementations at 60~Hz only.

        \begin{table}[t]
            \centering\footnotesize
            \caption{Benchmark processing times (ms) at the minimum 128-bit-secure ring dimensions.}
            \label{tab:processing_time}
            \setlength{\tabcolsep}{3pt}
            \begin{tabular}{@{}lrrrr@{}}
                \toprule
                Implementation & $N$ & Mean & P99 & Max \\
                \midrule
                \EFHEC & 8192 & 3.09 & 3.31 & 3.40 \\
                \CFHEC & 16,384 & 14.15 & 14.78 & 15.33 \\
                \bottomrule
            \end{tabular}
        \end{table}

        In the hardware trials at the minimum secure ring dimensions and $s_h=5.0$, the mean processing times were 3.39~ms for \EFHEC{} and 14.46~ms for \CFHEC{}, with equal weight given to each of the 20 trials per implementation.
        \label{txt:trial_means}

        Fig.~\ref{fig:computational_results}(b) shows the processing times by stage in a separate trial for each implementation using the same circuits at $s_h=4.5$.
        In that \CFHEC{} trial, encryption and decryption accounted for 68.0\% of the processing time.
        \label{txt:client_cost}

        It should be noted that the benchmark maxima are empirically observed values rather than strict worst-case execution-time bounds.
        During the 20 hardware trials per implementation at the minimum secure settings, \CFHEC{} missed 60 deadlines in 21,674 logged steps (0.28\%).
        \EFHEC{} missed one deadline across its 20 trials.
        The count includes late steps and steps recorded before an emergency stop, excluding the stop-triggering tick itself.
        \label{txt:step_count} Therefore, the overrun policy defined in Section~\ref{subsec:timing_measurement} remains necessary in practice, even when the benchmark times generally fit within the nominal period.

    \subsection{Control-Input Accuracy}\label{subsec:fidelity}

        Table~\ref{tab:numerical_fidelity} reports the root-mean-square (RMS) input errors in the offline tests.
        For \CFHEC{}, the polynomial approximation error is about 300 times the CKKS arithmetic error.
        \label{txt:accuracy_runs}

        \begin{table}[t]
            \centering\footnotesize
            \caption{RMS input errors at the minimum 128-bit-secure settings for 17 client runs and three server runs (Section~\ref{subsec:timing_measurement}). A dash denotes no polynomial approximation.}
            \label{tab:numerical_fidelity}
            \setlength{\tabcolsep}{4pt}
            \begin{tabular}{@{}lcc@{}}
                \toprule
                Implementation & CKKS error & Polynomial error \\
                \midrule
                \EFHEC & 2.9--5.7 $\mu$V & -- \\
                \CFHEC & 0.478 mV & 146.4 mV \\
                \bottomrule
            \end{tabular}
        \end{table}

        The same pattern holds in hardware trials of \CFHEC{} at $N=16{,}384$.
        The RMS of the approximation error is 37 mV inside the upright band and 106 mV outside it, whereas the overall CKKS RMS error remains at just 0.270 mV.
        At the upright equilibrium, the nonzero approximation values $\widehat d(0)\approx0.0587$ and $\widehat P_C(0)\approx-1.45\times10^{-5}$ slightly change the local velocity feedback.
        These values do not introduce a constant input bias because $\widehat\sigma(0)=0$.
        With $\widehat\sigma'(0)\approx2.113$, the change in the predicted pendulum-velocity coefficient is $k_Es_h\widehat d(0)\widehat P_C(0)\widehat\sigma'(0)/\Omega_\alpha$, approximately $-1.44\times10^{-6}$ V$\cdot$s/rad.
        Equation~\eqref{eq:hold_error_bound} describes error propagation along common plant features.
        The measured CKKS errors do not establish a uniform bound on the effective perturbations in \eqref{eq:local_iss}.

    \subsection{Communication Requirements}\label{subsec:communication}

        Beyond computation, a remote deployment must also accommodate the continuous exchange of ciphertexts.
        Based on matching OpenFHE serialization profiles, the estimated uncompressed upload and download sizes per time step are 0.394 and 0.263 MB for \EFHEC{}, and 1.84 and 0.526 MB for \CFHEC{} at their minimum secure settings (assuming 1 MB = $10^6$ bytes).
        Operating at 60 Hz, these sizes correspond to summed bidirectional data rates of 315.5 Mbit/s and 1.134 Gbit/s, respectively, excluding any standard network transport overhead.
        Furthermore, the one-time upload of encrypted parameters requires approximately 0.39 MB and 16.5 MB, respectively, excluding the evaluation keys.
        It is important to emphasize that these figures are serialization estimates rather than measured network traffic.
        Ultimately, the larger ring dimension and modulus required by \CFHEC{} significantly enlarge its ciphertexts, despite the fact that only 16 slots are utilized.

        For a remote deployment over a full-duplex link, capacity must be checked separately in each direction.
        Because the upload and download are sequential in the synchronous loop, the complete cycle must satisfy the deadline condition
        \begin{equation}
            \begin{split}
                t_{\mathrm{proc}}+t_{\mathrm{ser}}+8S_\uparrow/B_\uparrow
                +8S_\downarrow/B_\downarrow\\
                {}+t_{\mathrm{net}}+t_{\mathrm{IO}}\leq T_s,
            \end{split}\label{eq:network_budget}
        \end{equation}
        where $S_\uparrow$ and $S_\downarrow$ are the upload and download sizes in bytes, and $B_\uparrow$ and $B_\downarrow$ are the corresponding link rates in bits per second.
        The terms $t_{\mathrm{ser}}$, $t_{\mathrm{net}}$, and $t_{\mathrm{IO}}$ account for serialization and deserialization, residual network round-trip latency, and sensing and actuation, respectively.

        For \EFHEC{}, sequential transfer over a 1 Gbit/s link takes 5.26 ms. After accounting for the processing P99 and an assumed 0.5 ms I/O allowance, approximately 7.6 ms remains for serialization and residual network latency.

        For \CFHEC{}, sequential transfer alone takes 18.90 ms at 1 Gbit/s, exceeding the sampling period.
        At 10 Gbit/s, transfer takes 1.89 ms. Adding the processing P99 of 14.78 ms and the same I/O allowance gives 17.17 ms. Thus, under these link and I/O assumptions, the server-computed realization exceeds the 60 Hz sampling period even before serialization and residual network latency are included.
        \label{txt:remote_conclusion}

        CPU-based OpenFHE serialization and deserialization for \CFHEC{} averaged 7.80 ms per exchange over 20 cycles.
        \label{txt:serialization} At 10~Gbit/s with the assumed 0.5~ms I/O allowance, processing, serialization, and residual network latency must together fit within 14.28~ms.\label{txt:remote_target}

    \subsection{Numerical Results}\label{subsec:numerical_results}
        Table~\ref{tab:order_ablation} separates the effects of polynomial approximation and update order at zero processing delay.
        For each condition, we compute the median arrival speed over trials reaching $|\alpha|<0.20$ rad.
        We obtain 95\% percentile bootstrap intervals for the differences in medians from 4000 independent resamples within each condition.
        Using the previous held value increases the median arrival speed for both exact and polynomial functions, leaving more residual pendulum motion for the local stabilizer to remove.
        \label{txt:order_performance} The effect of approximation is smaller, and its interval includes zero for the previous-state order used by \CFHEC{}.

        \begin{table}[t]
            \centering\footnotesize
            \caption{Arrival-speed differences in the calibrated simulation, 400 seeds per condition. Order: previous minus updated; approximation: polynomial minus exact. Units: rad/s.}
            \label{tab:order_ablation}
            \setlength{\tabcolsep}{4pt}
            \begin{tabular}{@{}lrr@{}}
                \toprule
                Comparison & Difference in medians & 95\% interval \\
                \midrule
                Order, exact & 2.35 & [1.89, 2.90] \\
                Order, polynomial & 1.88 & [1.24, 2.48] \\
                Approximation, updated & 0.74 & [0.19, 1.29] \\
                Approximation, previous & 0.26 & [$-0.38$, 0.77] \\
                \bottomrule
            \end{tabular}
        \end{table}

        The fitted approximation has a small effect on arrival speed in the nominal sensitivity study, whereas amplified residuals increase it substantially.
        \label{txt:sensitivity_interpretation} On the first 300 seeds, multipliers $\lambda=0,1,2,6$ give median arrival speeds of 7.71, 7.75, 8.47, and 12.88 rad/s, respectively.
        The difference in median arrival speed between the fitted and exact functions is 0.04~rad/s on this subset (95\% interval $[-0.63,0.70]$), consistent with the result for all 400 seeds in Table~\ref{tab:order_ablation}.
        Amplifying only the residual of $\widehat\sigma$, $\widehat d$, or $\widehat P_C$ sixfold while retaining the other fits gives medians of 12.14, 8.38, and 7.76 rad/s, respectively.
        The velocity-dependent approximation $\widehat\sigma$ thus has the largest effect in this test.

        Small command perturbations have little effect on this metric in the reported tests.
        Using the same first 300 seeds, we test the plaintext counterpart of \CFHEC{} at the nominal settings $t_d=14.16$ ms and $\tau=22.49$ ms by applying independent zero-mean Gaussian perturbations to the command corresponding to the decrypted output before startup excitation and saturation.
        Standard deviations of 0, 1, and 10 mV give arrival-speed medians of 8.65, 8.72, and 8.70 rad/s, respectively.

        The local stability condition depends on the processing delay $t_d$ and prediction horizon $\tau$.
        For the identified plant, we use nominal delays of 3.06~ms (\EFHEC{}) and 14.16~ms (\CFHEC{}) based on the pre-trial estimates used for prediction in \eqref{eq:prediction}.
        At zero delay and at the \EFHEC{} delay, $r(J)=0.9913$ for horizons of 8.33 and 11.39 ms, respectively.
        At the \CFHEC{} delay, the 22.49 ms horizon gives a dominant eigenvalue of $-1.2001$, so this linearization is unstable.
        Along $\tau=t_d+T_s/2$, the stability boundary is $t_d\approx9.51$ ms ($\tau\approx17.85$ ms).

        With the calibrated plant and the original predictor and LQR parameters, the dominant eigenvalue at the \CFHEC{} setting is $-1.180$, and the boundary is at $t_d\approx9.74$~ms.\label{txt:calibrated_check} The conditional local stability result therefore does not certify the implemented server-computed setting.
        \label{txt:server_local_limit} The hardware experiments instead demonstrate holding over a finite observation window in the complete loop, which includes friction and actuator compensation omitted from the smooth local model.

        For the identified plant at the same server delay, $\tau=t_d$ gives $r(J)=0.9910$, identifying a candidate for further closed-loop evaluation with the 15 Hz filter.
        At the implemented delay and horizon, an ideal unfiltered-velocity model gives $r(J)=0.9912$, motivating joint predictor and velocity-filter tuning.
        \label{txt:ideal_velocity}

\section{Discussion}\label{sec:discussion}

    The experimental results demonstrate that a control task requiring large nonlinear motion prior to stabilization can be successfully executed through encrypted computation.
    The comparison of the two realizations further quantifies the processing and numerical costs associated with different extents of computational delegation.

    \subsection{Requirements for Each Realization}\label{subsec:discussion_partition}

        \EFHEC{} accomplishes the complete control task by delegating only the encrypted inner product.
        This lightweight delegation is particularly suitable when the client possesses sufficient capability to evaluate nonlinear features locally and the available processing time is strictly limited.
        This allocation of computation is consistent with the local-feature approaches in \cite{Takeda2025,Holaza2026}.
        In contrast, \CFHEC{} delegates the nonlinear input calculation and the held-energy update to the server, demonstrating a broader scope of confidential computation at the same sampling rate and security level.

        At each sample, the client limits and re-encrypts the updated held state, restoring ciphertext levels so that the same depth-6 server circuit can evaluate successive samples without server-side bootstrapping.
        In contrast, ENClose uses functional bootstrapping for nonlinear evaluation \cite{Bian2026}, while the lifted-state realization in \cite{Jung2026Nonlinear} refreshes retained ciphertexts through bootstrapping.
        \label{txt:bootstrap_comparison} However, this broader delegation demands significantly greater cryptographic resources at both endpoints.
        In the \CFHEC{} timing profile in Fig.~\ref{fig:computational_results}(b), encryption and decryption account for 68.0\% of processing time, so substantial cryptographic work remains at the client even when nonlinear evaluation is delegated to the server.
        Therefore, the choice between these realizations must be guided by the required extent of computational delegation and the hardware resources available for both client-side and server-side processes.

    \subsection{Approximation and Control Performance}\label{subsec:discussion_accuracy}

        For the \CFHEC{} realization, polynomial approximation constitutes the dominant source of input error.
        Consequently, increasing the precision of CKKS encryption alone would yield little improvement in the total discrepancy.
        The simulations identify the velocity-dependent polynomial $\widehat\sigma$ as a priority for refinement.
        Both its accuracy and the state-update order affect residual motion at entry, so changes to either require closed-loop evaluation.

        Meeting the sampling deadline alone does not ensure local stability.
        The results for the shorter horizon and the ideal velocity signal motivate joint tuning of the predictor and velocity filter.
        Future work will address swing-up capture under saturation, arm limits, and nonsmooth actuator dynamics, and establish uniform CKKS perturbation bounds and a certified local neighborhood.

    \subsection{Scope and Further Evaluation}\label{subsec:discussion_scope}

        The present evidence is limited to a single physical plant, a specific computing platform, and two distinct assignments of controller computation.
        Because the client and the server shared a single workstation during the experiments, the measured processing times inherently exclude network transport delays.
        The timing analysis suggests that a more compact ciphertext format could reduce transfer time and that optimized CKKS routines on faster client hardware could accelerate encryption and decryption.
        Future remote-deployment tests will measure complete-cycle latency and jitter between physically separated hosts, including serialization and I/O. Furthermore, it must be emphasized that homomorphic encryption solely ensures data confidentiality.
        It does not replace the need for secure authentication or data integrity protection.
        Future experiments on other nonlinear plants should vary the delegated calculations and the multiplicative depth to assess how well the observed timing and error patterns generalize.

\section{Conclusion}\label{sec:conclusion}

    This study developed and evaluated two encrypted controller implementations on a rotary inverted pendulum, a benchmark system that strictly requires nonlinear swing-up prior to local upright stabilization.
    The first implementation evaluates the original nonlinear functions on the client and delegates only the encrypted inner product.
    The second uses polynomial approximations so that the server can also compute the nonlinear input and the raw state update on encrypted data.

    In hardware experiments on a shared workstation, both implementations achieved automatic swing-up followed by upright stabilization at 60 Hz using CKKS parameters providing 128-bit security.
    The server-computed implementation required more processing time and larger ciphertexts.
    Polynomial approximation contributed more to its input error than CKKS arithmetic did.

    For remote deployment, the timing analysis identifies encryption, decryption, and ciphertext transfer as priorities for reducing latency.
    Future work will assess closed-loop performance on separate hosts and extend the stability analysis to the full swing-up maneuver.

\section*{Acknowledgment}
    The authors would like to express their sincere gratitude to Prof. Kiminao Kogiso and Hiroaki Kawase (The University of Electro-Communications) for their valuable comments and fruitful discussions related to this work.

    The authors used the generative AI tools Claude Opus 5.5 (Anthropic) and GPT-6 Astra (OpenAI) for language editing, reviewed the text, and retain full responsibility for its content.

{\footnotesize
    \bibliographystyle{IEEEtran}
    \bibliography{references}

@INPROCEEDINGS{Kogiso2015,
  author={Kogiso, Kiminao and Fujita, Takahiro},
  booktitle={2015 54th IEEE Conference on Decision and Control (CDC)}, 
  title={Cyber-security enhancement of networked control systems using homomorphic encryption}, 
  year={2015},
  volume={},
  number={},
  pages={6836-6843},
  doi={10.1109/CDC.2015.7403296}}

@article{Kishida2019,
author = {Kishida, Masako},
title = {Encrypted control system with quantiser},
journal = {IET Control Theory \& Applications},
volume = {13},
number = {1},
pages = {146-151},
doi = {10.1049/iet-cta.2018.5764},
year = {2019}
}

@ARTICLE{Kim2023,
  author={Kim, Junsoo and Shim, Hyungbo and Han, Kyoohyung},
  journal={IEEE Transactions on Automatic Control}, 
  title={Dynamic Controller That Operates Over Homomorphically Encrypted Data for Infinite Time Horizon}, 
  year={2023},
  volume={68},
  number={2},
  pages={660-672},
  doi={10.1109/TAC.2022.3142124}}

@ARTICLE{Jang2025,
  author={Jang, Yeongjun and Lee, Joowon and Min, Seonhong and Kwak, Hyesun and Kim, Junsoo and Song, Yongsoo},
  journal={IEEE Transactions on Control of Network Systems}, 
  title={{Ring-LWE}-Based Encrypted Controller With Unlimited Number of Recursive Multiplications and Effect of Error Growth}, 
  year={2025},
  volume={12},
  number={4},
  pages={2604-2616},
  doi={10.1109/TCNS.2025.3583610}}

@article{SchulzeDarup2020,
author = {Schulze Darup, Moritz},
title = {Encrypted polynomial control based on tailored two-party computation},
journal = {International Journal of Robust and Nonlinear Control},
volume = {30},
number = {11},
pages = {4168-4187},
doi = {10.1002/rnc.5003},
year = {2020}
}

@article{Astrom2000,
title = {Swinging up a pendulum by energy control},
journal = {Automatica},
volume = {36},
number = {2},
pages = {287-295},
year = {2000},
issn = {0005-1098},
doi = {10.1016/S0005-1098(99)00140-5},
author = {K.J. {\AA}str{\"o}m and K. Furuta}
}

@InProceedings{Cheon2017,
author="Cheon, Jung Hee and Kim, Andrey and Kim, Miran and Song, Yongsoo",
editor="Takagi, Tsuyoshi and Peyrin, Thomas",
title="Homomorphic Encryption for Arithmetic of Approximate Numbers",
booktitle="Advances in Cryptology -- ASIACRYPT 2017",
year="2017",
publisher="Springer International Publishing",
address="Cham",
pages="409--437",
isbn="978-3-319-70694-8",
}

@article{Bossuat2025,
     author={Jean-Philippe Bossuat and Rosario Cammarota and Ilaria Chillotti and Benjamin R. Curtis and Wei Dai and Huijing Gong and others},
     title={Security Guidelines for Implementing Homomorphic Encryption},
     volume={1},
     number={4},
     year={2025},
     date={2025-01-13},
     issn={3006-5496},
     doi={10.62056/anxra69p1},
     journal={{IACR} Communications in Cryptology},
     publisher={International Association for Cryptologic Research}
}

@INPROCEEDINGS{FIDESlib2025,
  author={Agull{\'o}-Domingo, Carlos and Vera-L{\'o}pez, {\'O}scar and Guzelhan, Seyda and Daksha, Lohit and Jerari, Aymane El and Shivdikar, Kaustubh and others},
  booktitle={2025 IEEE International Symposium on Performance Analysis of Systems and Software (ISPASS)}, 
  title={{FIDESlib}: A Fully-Fledged Open-Source {FHE} Library for Efficient {CKKS} on {GPU}s}, 
  year={2025},
  volume={},
  number={},
  pages={1-3},
  doi={10.1109/ISPASS64960.2025.00045},
  note={Software repository: \url{https://github.com/CAPS-UMU/FIDESlib}}}

@inproceedings{OpenFHE2022,
      author = {Al Badawi, Ahmad and Bates, Jack and Bergamaschi, Flavio and Cousins, David Bruce and Erabelli, Saroja and Genise, Nicholas and others},
      title = {{OpenFHE}: Open-Source Fully Homomorphic Encryption Library},
      year = {2022},
      publisher = {Association for Computing Machinery},
      address = {New York, NY, USA},
      doi = {10.1145/3560827.3563379},
      booktitle = {Proceedings of the 10th Workshop on Encrypted Computing \& Applied Homomorphic Cryptography},
      pages = {53-63},
      numpages = {11},
      location = {Los Angeles, CA, USA},
      series = {WAHC'22},
      note = {Software repository: \url{https://github.com/openfheorg/openfhe-development}; version 1.5.1 used in this study}
}

@misc{QuanserQubeServo3,
  author       = {{Quanser}},
  title        = {{Qube-Servo 3}},
  howpublished = {Product information},
  year         = {2026},
  url          = {https://www.quanser.com/products/qube-servo-3/},
  note         = {Accessed: Aug. 30, 2026}
}

@article{Astrom2008,
title = {A family of smooth controllers for swinging up a pendulum},
journal = {Automatica},
volume = {44},
number = {7},
pages = {1841-1848},
year = {2008},
issn = {0005-1098},
doi = {10.1016/j.automatica.2007.10.040},
author = {K.J. {\AA}str{\"o}m and J. Aracil and F. Gordillo}
}

@article{Tran2020,
title = {Implementing homomorphic encryption based secure feedback control},
journal = {Control Engineering Practice},
volume = {97},
pages = {104350},
year = {2020},
issn = {0967-0661},
doi = {10.1016/j.conengprac.2020.104350},
author = {Julian Tran and Farhad Farokhi and Michael Cantoni and Iman Shames}
}

@INPROCEEDINGS{Schlueter2024,
  author={Schl{\"u}ter, Nils and Kim, Junsoo and {Schulze Darup}, Moritz},
  booktitle={2024 European Control Conference (ECC)}, 
  title={A Code-Driven Tutorial on Encrypted Control: From Pioneering Realizations to Modern Implementations}, 
  year={2024},
  volume={},
  number={},
  pages={914-920},
  doi={10.23919/ECC64448.2024.10590948}}

@ARTICLE{Teranishi2024,
  author={Teranishi, Kaoru and Sadamoto, Tomonori and Kogiso, Kiminao},
  journal={IEEE Transactions on Control of Network Systems}, 
  title={Input--Output History Feedback Controller for Encrypted Control With Leveled Fully Homomorphic Encryption}, 
  year={2024},
  volume={11},
  number={1},
  pages={271-283},
  doi={10.1109/TCNS.2023.3280460}}

@ARTICLE{Takeda2025,
  author={Takeda, Yuta and Shin, Takaya and Teranishi, Kaoru and Kogiso, Kiminao},
  journal={IEEE/ASME Transactions on Mechatronics}, 
  title={Encrypted Simultaneous Control of Joint Angle and Stiffness of Antagonistic Pneumatic Artificial Muscle Actuator by Polynomial Approximation}, 
  year={2025},
  volume={30},
  number={1},
  pages={715-726},
  doi={10.1109/TMECH.2024.3405189}}

@INPROCEEDINGS{Teranishi2020AIM,
  author={Teranishi, Kaoru and Kogiso, Kiminao and Ueda, Jun},
  booktitle={2020 IEEE/ASME International Conference on Advanced Intelligent Mechatronics (AIM)}, 
  title={Encrypted Feedback Linearization and Motion Control for Manipulator with Somewhat Homomorphic Encryption}, 
  year={2020},
  volume={},
  number={},
  pages={613-618},
  doi={10.1109/AIM43001.2020.9158986}}

@InProceedings{LiMicciancio2021,
author="Li, Baiyu
and Micciancio, Daniele",
editor="Canteaut, Anne
and Standaert, Fran{\c{c}}ois-Xavier",
title="On the Security of Homomorphic Encryption on Approximate Numbers",
booktitle="Advances in Cryptology -- EUROCRYPT 2021",
year="2021",
publisher="Springer International Publishing",
address="Cham",
pages="648--677",
isbn="978-3-030-77870-5"
}

@ARTICLE{TeranishiTanaka2025,
  author={Teranishi, Kaoru and Tanaka, Takashi},
  journal={IEEE Transactions on Control of Network Systems}, 
  title={Client-Aided Secure Two-Party Computation of Dynamic Controllers}, 
  year={2025},
  volume={12},
  number={4},
  pages={2967-2979},
  doi={10.1109/TCNS.2025.3600860}}

@article{Teixeira2015,
title = {A secure control framework for resource-limited adversaries},
journal = {Automatica},
volume = {51},
pages = {135-148},
year = {2015},
issn = {0005-1098},
doi = {https://doi.org/10.1016/j.automatica.2014.10.067},
url = {https://www.sciencedirect.com/science/article/pii/S0005109814004488},
author = {André Teixeira and Iman Shames and Henrik Sandberg and Karl Henrik Johansson}
}

@ARTICLE{SchulzeDarup2021,
  author={Schulze Darup, Moritz and Alexandru, Andreea B. and Quevedo, Daniel E. and Pappas, George J.},
  journal={IEEE Control Systems}, 
  title={Encrypted Control for Networked Systems: An Illustrative Introduction and Current Challenges}, 
  year={2021},
  volume={41},
  number={3},
  pages={58-78},
  doi={10.1109/MCS.2021.3062956}}

@techreport{Rescorla2018,
  author = {Rescorla, Eric},
  title = {The Transport Layer Security ({TLS}) Protocol Version 1.3},
  institution = {Internet Engineering Task Force},
  type = {RFC},
  number = {8446},
  year = {2018},
  month = aug,
  doi = {10.17487/RFC8446},
  url = {https://www.rfc-editor.org/rfc/rfc8446}
}

@article{Farokhi2017,
title = {Secure and private control using semi-homomorphic encryption},
journal = {Control Engineering Practice},
volume = {67},
pages = {13-20},
year = {2017},
issn = {0967-0661},
doi = {https://doi.org/10.1016/j.conengprac.2017.07.004},
url = {https://www.sciencedirect.com/science/article/pii/S0967066117301557},
author = {Farhad Farokhi and Iman Shames and Nathan Batterham}
}

@article{SchulzeDarup2018MPC,
  author={Schulze Darup, Moritz and Redder, Adrian and Shames, Iman and Farokhi, Farhad and Quevedo, Daniel},
  journal={IEEE Control Systems Letters}, 
  title={Towards Encrypted {MPC} for Linear Constrained Systems}, 
  year={2018},
  volume={2},
  number={2},
  pages={195-200},
  doi={10.1109/LCSYS.2017.2779473}}

@article{Bian2025,
  author={Bian, Song and Fu, Yunhao and Zhao, Dong and Pan, Haowen and Jin, Yuexiang and Sun, Jiayue and Qiao, Hui and Guan, Zhenyu},
  journal={IEEE Transactions on Information Forensics and Security}, 
  title={{FHECAP}: An Encrypted Control System With Piecewise Continuous Actuation}, 
  year={2025},
  volume={20},
  number={},
  pages={4551-4566},
  doi={10.1109/TIFS.2025.3558580}}

@article{Bian2026,
  author={Bian, Song and Jin, Yuexiang and Zhao, Dong and Fu, Yunhao and Pan, Haowen and Chen, Yi and Zhang, Bo and Ren, Changrui and Yin, Peng and Dong, Jin and Guan, Zhenyu},
  journal={IEEE Transactions on Information Forensics and Security}, 
  title={{ENClose}: Encrypted Nonlinear Closed-Loop Control Over Fully Homomorphic Encryption}, 
  year={2026},
  volume={21},
  number={},
  pages={3928-3943},
  doi={10.1109/TIFS.2026.3683287}}

@INPROCEEDINGS{Kogiso2018PID,
  author={Kogiso, Kiminao and Baba, Rikuna and Kusaka, Masahiro},
  booktitle={2018 IEEE/ASME International Conference on Advanced Intelligent Mechatronics (AIM)}, 
  title={Development and Examination of Encrypted Control Systems}, 
  year={2018},
  volume={},
  number={},
  pages={1338-1343},
  doi={10.1109/AIM.2018.8452372}}

@INPROCEEDINGS{Baldi2026MPC,
  author={Baldi, M. and Brasili, E. and Chiaraluce, F. and Mechri, R. El and Ippoliti, G. and Orlando, G.},
  booktitle={2026 34th Mediterranean Conference on Control and Automation (MED)}, 
  title={Encrypted {MPC} Design using Orthonormal Functions to Control Distributed Electrical Drive Systems}, 
  year={2026},
  volume={},
  number={},
  pages={1004-1009},
  doi={10.1109/MED70602.2026.11598112}}

@article{Marcantoni2023,
  author={Marcantoni, Matteo and Jayawardhana, Bayu and Chaher, Mariano Perez and Bunte, Kerstin},
  journal={IEEE Control Systems Letters}, 
  title={Secure Formation Control via Edge Computing Enabled by Fully Homomorphic Encryption and Mixed Uniform-Logarithmic Quantization}, 
  year={2023},
  volume={7},
  number={},
  pages={395-400},
  doi={10.1109/LCSYS.2022.3188944}}

@misc{Holaza2026,
      title={Safety and Security: Experimental Validation of Encrypted Model Predictive Control}, 
      author={Juraj Holaza and Martin Kalúz and Matúš Furka and Martin Klaučo and Juraj Oravec},
      year={2026},
      eprint={2607.21136},
      archivePrefix={arXiv},
      primaryClass={eess.SY},
      url={https://arxiv.org/abs/2607.21136}, 
}

@article{JiangWang2001,
title = {Input-to-state stability for discrete-time nonlinear systems},
journal = {Automatica},
volume = {37},
number = {6},
pages = {857-869},
year = {2001},
issn = {0005-1098},
doi = {https://doi.org/10.1016/S0005-1098(01)00028-0},
url = {https://www.sciencedirect.com/science/article/pii/S0005109801000280},
author = {Zhong-Ping Jiang and Yuan Wang}
}

@misc{Jung2026Nonlinear,
      title={Computationally Efficient Nonlinear Encrypted Dynamic Control with Fully Homomorphic Encryption}, 
      author={Saebyul Jung and Taeseong Kim and Hanee Rhee and Yeongjun Jang and Junsoo Kim and Jung Hee Cheon},
      year={2026},
      eprint={2612.06742},
      archivePrefix={arXiv},
      primaryClass={cs.CR},
      url={https://arxiv.org/abs/2612.06742}, 
}
}
\end{document}